\pdfoutput=1
\documentclass[journal]{IEEEtran}

\usepackage[T1]{fontenc}
\usepackage{amsmath,amssymb,amsthm}
\usepackage{microtype}
\usepackage{xurl}
\usepackage{graphicx}
\usepackage{booktabs}
\usepackage[ruled,vlined,linesnumbered]{algorithm2e}
\usepackage{flafter}
\usepackage{cite}
\usepackage{xcolor}
\usepackage{tikz}
\usetikzlibrary{positioning,arrows.meta,fit,calc,decorations.pathreplacing,backgrounds}
\usepackage{balance}
\usepackage[hidelinks]{hyperref}
\definecolor{qblue}{HTML}{1F5FA8}
\newcommand{\Ujoin}{U_{\mathrm{join}}}
\newtheorem{theorem}{Theorem}
\newtheorem{lemma}[theorem]{Lemma}

\newtheorem{proposition}[theorem]{Proposition}
\newtheorem{corollary}[theorem]{Corollary}

\hypersetup{
  pdftitle={Gate-Level Implementation of the Quantum Pathwise Lasso},
  pdfauthor={Nausherwan Malik, Muhammad Faryad, Tushar Vaidya},
  pdfkeywords={Lasso, quantum algorithms, finite precision, coherent data access}
}

\begin{document}
\clubpenalty=10000
\widowpenalty=10000
\displaywidowpenalty=10000

\title{Gate-Level Implementation of the\\ Quantum Pathwise Lasso}

\author{Nausherwan Malik\textsuperscript{1}, Muhammad Faryad\textsuperscript{2}, and Tushar Vaidya\textsuperscript{3,*}\\
\textsuperscript{1}Department of Electrical Engineering, Lahore University of Management Sciences, Lahore 54792, Pakistan\\
\textsuperscript{2}Department of Physics, Lahore University of Management Sciences, Lahore 54792, Pakistan\\
\textsuperscript{3}School of Physical and Mathematical Sciences, Nanyang Technological University, Singapore
\thanks{\textsuperscript{*}Corresponding author: Tushar Vaidya (email: tushar.vaidya@ntu.edu.sg).}}

\maketitle

\begin{abstract}\boldmath
Quantum algorithms for the pathwise Lasso offer a quadratic improvement in query complexity over classical search, while their implementation costs remain unquantified. We construct gate-level circuit implementations of Doriguello \textit{et al.}'s exact and approximate quantum selectors, validate them through circuit simulations and component tests, and report their gate counts and qubit requirements. A division-free comparator compares joining times exactly on encoded data. For finite precision, we derive sufficient conditions to preserve individual joining decisions and prove that their dependence on the decision margin cannot be removed in the worst case. Efficient arithmetic techniques reduce the number of Toffoli gates by a factor of up to~74, at the expense of additional qubits. With explicit tree lookup, each oracle call requires $\Theta(D)$ gates for $D$ candidate features, giving a total search cost of $\Theta(D^{3/2})$ gates, compared with $\Theta(D)$ for a classical scan at fixed row count and precision. In the worst case, any selector using stateless, measurement-free row lookups requires $\smash{\tilde\Omega}(D^{3/2})$ gates, which identifies data access as the main obstacle to a gate-level speedup. We also implement the dequantised classical baseline of Doriguello \textit{et al.} and characterise its sampling requirements on the tested designs.
\end{abstract}


\section{Introduction}\label{sec:introduction}

\begin{figure*}[t]
  \centering
  \resizebox{\textwidth}{!}{
\definecolor{win}{RGB}{216,90,48}
\definecolor{bnd}{RGB}{83,74,183}
\definecolor{qry}{RGB}{29,158,117}
\begin{tikzpicture}[
    font=\footnotesize, >={Stealth[length=4pt]},
    box/.style={draw, rounded corners=2pt, align=center, font=\footnotesize,
                text width=1.62cm, minimum height=0.85cm, inner sep=1pt},
    lab/.style={font=\footnotesize},
  ]

\begin{scope}
  \node[anchor=west, font=\small\bfseries] at (-0.5,2.95) {(a) Joining times};
  \node[anchor=west, lab] at (-0.5,2.45)
    {correlation with the residual: $a_i+\lambda b_i$};
  \fill[bnd!8] (0,2) -- (5,0) -- (0,-2) -- cycle;
  \draw[bnd, thick] (0,2) -- (5,0) -- (0,-2);
  \node[left, bnd] at (0,2)  {$+\lambda$};
  \node[left, bnd] at (0,-2) {$-\lambda$};
  \draw[gray!65, thick] (0,0.2)  -- (3.75,0.5);  \fill[gray!65] (3.75,0.5)  circle (1.7pt);
  \draw[gray!65, thick] (0,-0.6) -- (2.75,-0.9); \fill[gray!65] (2.75,-0.9) circle (1.7pt);
  \node[gray, lab, anchor=north west] at (2.85,-1.0) {later joins};
  \draw[win, very thick] (0,0.7) -- (2,1.2);
  \fill[win] (2,1.2) circle (2.3pt);
  \draw[densely dashed, gray] (2,1.2) -- (2,-2.4);
  \node[win, lab, anchor=south west, align=left] at (2.1,1.5)
    {next join: largest\\ joining time};
  \draw[->] (0,-2.4) -- (5.3,-2.4);
  \foreach \x/\l in {0/{\lambda_t}, 2/{\lambda^\ast}, 5/{0}}
    \draw (\x,-2.33) -- (\x,-2.47) node[below] {$\l$};
  \node[lab] at (2.5,-3.05) {$\lambda$ decreases along the path $\longrightarrow$};
\end{scope}
\begin{scope}[xshift=6.1cm]
  \node[anchor=west, font=\small\bfseries] at (0,2.95) {(b) Cost of the joining search};
  \draw[gray, densely dashed, rounded corners=3pt] (0,0.85) rectangle (7.55,2.55);
  \node[anchor=west, lab] at (0.05,2.3)
    {one oracle call, all $D$ candidates in superposition};
  \node[box, draw=win, fill=win!15] (L) at (0.97,1.425) {\textbf{Load data}\\ $\propto D$ per call};
  \node[box, draw=gray, fill=gray!8] (M) at (2.84,1.425) {\textbf{Arithmetic}\\ fixed-point};
  \node[box, draw=gray, fill=gray!8] (C) at (4.71,1.425) {\textbf{Compare}\\ division-free};
  \node[box, draw=gray, fill=gray!8] (U) at (6.58,1.425) {\textbf{Uncompute}\\ reversible};
  \draw[->] (L) -- (M); \draw[->] (M) -- (C); \draw[->] (C) -- (U);
  \draw[->, rounded corners=4pt] (7.2,0.85) -- (7.2,0.42) -- (0.35,0.42) -- (0.35,0.85);
  \node[lab, fill=white, inner sep=1.5pt] at (3.775,0.42) {repeat $\approx\sqrt{D}$ times};
  \foreach \y/\l in {-0.45/Classical scan, -1.45/{Quantum, queries}, -2.45/{Quantum, gates}}
    \node[anchor=west, lab] at (0,\y) {\l};
  \fill[gray!45] (2.35,-0.67)  rectangle (4.45,-0.23);
  \node[anchor=west, lab] at (4.5,-0.45) {$\propto D$};
  \fill[qry!70]  (2.35,-1.67) rectangle (3.05,-1.23);
  \node[anchor=west, lab] at (3.1,-1.45) {$\propto \sqrt{D}$ \ (the promise)};
  \fill[win]     (2.35,-2.67)  rectangle (7.0,-2.23);
  \node[anchor=east, lab, text=white] at (6.95,-2.45) {$\propto D\sqrt{D}$};
\end{scope}

\begin{scope}[xshift=14.25cm]
  \node[anchor=west, font=\small\bfseries] at (0,2.95) {(c) Finite precision};
  \node[anchor=west, lab, align=left] at (0,1.9)   {exact};
  \node[anchor=west, lab, align=left] at (0,0.45)  {few bits:\\ order may flip};
  \node[anchor=west, lab, align=left] at (0,-1.0)  {$f\ge f^\ast$:\\ order kept};
  \fill[win]     (2.9,1.9) circle (2.2pt) node[below=1pt, lab, text=win] {$\lambda_A$};
  \fill[gray!70] (3.7,1.9) circle (2.2pt) node[below=1pt, lab, text=gray] {$\lambda_B$};
  \draw[decorate, decoration={brace, amplitude=3pt}] (2.9,2.08) -- (3.7,2.08)
    node[midway, above=2pt, lab] {$\Delta$};
  \draw[|-|, win, line width=1.6pt, opacity=.45]     (2.3,0.57) -- (3.5,0.57);
  \draw[|-|, gray, line width=1.6pt, opacity=.45]    (3.1,0.33) -- (4.3,0.33);
  \fill[win]  (3.35,0.57) +(0,-2.4pt) -- +(2.4pt,0) -- +(0,2.4pt) -- +(-2.4pt,0) -- cycle;
  \fill[gray] (3.20,0.33) +(0,-2.4pt) -- +(2.4pt,0) -- +(0,2.4pt) -- +(-2.4pt,0) -- cycle;
  \draw[|-|, win, line width=1.6pt, opacity=.45]     (2.65,-0.88) -- (3.15,-0.88);
  \draw[|-|, gray, line width=1.6pt, opacity=.45]    (3.45,-1.12) -- (3.95,-1.12);
  \fill[win]  (3.05,-0.88) +(0,-2.4pt) -- +(2.4pt,0) -- +(0,2.4pt) -- +(-2.4pt,0) -- cycle;
  \fill[gray] (3.55,-1.12) +(0,-2.4pt) -- +(2.4pt,0) -- +(0,2.4pt) -- +(-2.4pt,0) -- cycle;
    \draw[->] (0.3,-2.3) -- (4.5,-2.3);
  \node[lab, anchor=north] at (2.4,-2.37) {$\lambda$ decreases along the path $\longrightarrow$};
\end{scope}
\end{tikzpicture}%
}
  \caption{Overview.
(a)~The next joining event (orange) is the largest
admissible intersection of the inactive-feature
correlations with the boundaries $\pm\lambda$.
(b)~Explicit tree lookup yields a quantum search cost
of $\Theta(D^{3/2})$ versus $\Theta(D)$ for a classical
scan at fixed row count, precision, and confidence.
(c)~Encoding errors (bars) can tie or reverse candidate
ordering (diamonds) when $E>\Delta/2$.
Under the sufficient-precision conditions,
$f\ge f^*$ preserves the winner.}
  \label{fig:overview}
\end{figure*}
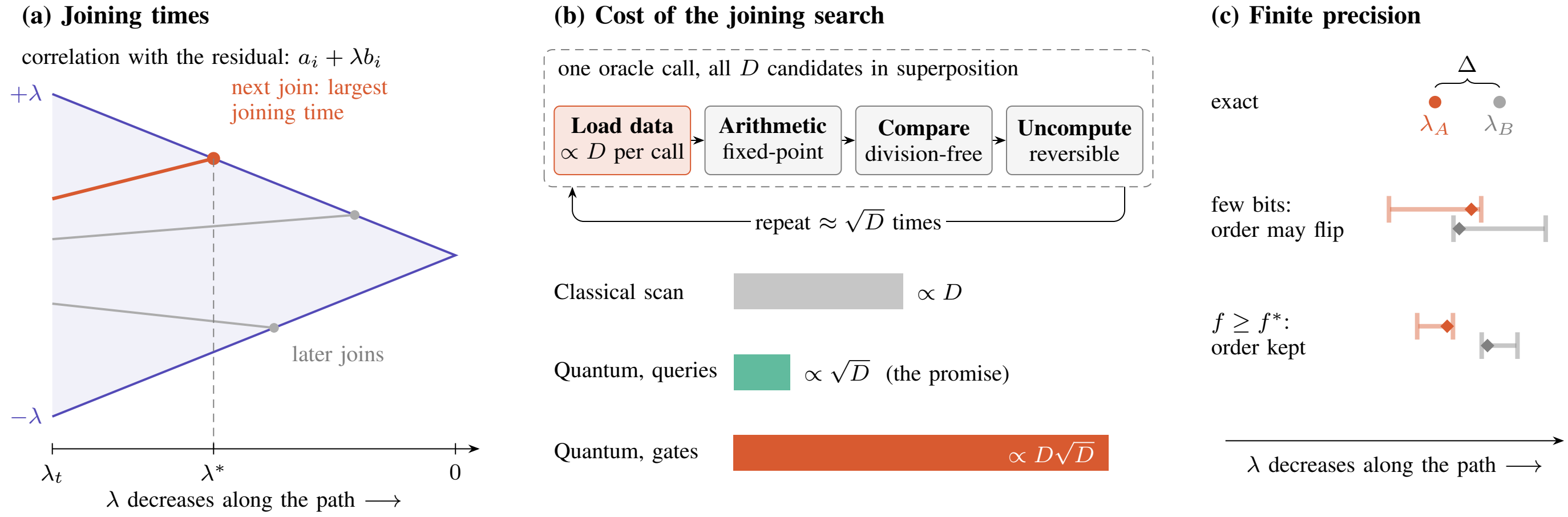

Linear regression predicts a target from a weighted sum of features. Ordinary least squares (OLS) chooses the weights that minimise the squared error. When there are many features, or the features are strongly correlated, OLS becomes unstable and small changes in the data give very different weights~\cite{Hoerl1970}. The Lasso~\cite{Tibshirani1996} addresses this by adding an $\ell_1$ penalty on the weights. The penalty drives some weights exactly to zero, which produces a sparse model for the data. The Lasso therefore selects features as well as fitting them, and the penalty strength $\lambda$ controls how many features it keeps.

The Lasso is especially useful when the features outnumber the observations. For example, genome-wide association studies measure hundreds of thousands of genetic markers per person~\cite{Wu2009}, and gene-expression studies may measure thousands of genes on fewer than a hundred patients~\cite{Golub1999}. In this regime, OLS has no unique solution, because infinitely many weight vectors fit the data exactly. Principal component analysis (PCA) reduces the dimension by building new variables, but each one mixes all the original features~\cite{Jolliffe2016}. The Lasso instead keeps a small subset of the original features, at most as many as there are observations, which gives a model that is easier to interpret.

To choose the optimal value of $\lambda$, instead of solving the Lasso problem independently at each regularisation parameter, pathwise algorithms trace how the solution changes as the parameter decreases. The path consists of segments separated by events at which features enter or leave the active set. Finding the next entering feature requires evaluating a joining candidate for every inactive feature. Given the current residual and path direction, a direct scan requires $O(n|I|)$ arithmetic operations, where $n$ is the number of observations and $I$ is the inactive feature set~\cite{Osborne2000,Efron2004}.

This repeated search motivates the use of quantum algorithms. A quantum computer stores information in qubits, which can be in a superposition of the classical states $0$ and $1$. A register of $q$ qubits can therefore hold a superposition over all $2^q$ basis states, and a quantum algorithm acts on all of them at once. Measuring a quantum system returns only one outcome, so algorithms use interference to make the desired answer likely~\cite{NielsenChuang2010}. The resulting advantage depends on the problem. Shor's algorithm factors integers exponentially faster than the best known classical method~\cite{Shor1997}, whereas Grover's algorithm searches $N$ unstructured items with $O(\sqrt N)$ queries instead of $O(N)$, a quadratic improvement that is provably optimal~\cite{Grover1996,Bennett1997}. Such advantages are usually stated in query complexity, which counts calls to an oracle that evaluates the problem data. Present devices are small and noisy~\cite{Preskill2018}, so most algorithms with a proven advantage target future fault-tolerant machines.

Doriguello \textit{et al.}~\cite{Doriguello2025} use quantum search to propose exact and approximate quantum algorithms for the Lasso path. The exact algorithm evaluates every joining time in superposition and uses the minimum-finding algorithm of D\"urr and H\o{}yer, which is built on Grover search, to find the next joining event. It needs only $O(\sqrt{|I|})$ queries to search the $|I|$ inactive features, compared with $O(|I|)$ classically~\cite{Durr1996}. The approximate algorithm estimates the joining times with amplitude estimation~\cite{Brassard2002}, which lowers the cost of each evaluation in exchange for selecting a feature whose joining time is close to, rather than exactly, the largest. The approximate algorithm keeps the quadratic improvement in the number of features and, for Gaussian data, its cost per iteration grows only polylogarithmically with the number of observations~\cite{Doriguello2025}.

Query complexity alone, however, does not determine the complete cost of a quantum algorithm. A query analysis assigns unit cost to each oracle call, whereas an implementation must realise every oracle as a circuit of elementary gates. End-to-end resource estimates for the quantum linear-system algorithm, applied to electromagnetic scattering, show that once all subroutines are compiled, including the oracles that supply the matrix and the right-hand side, the oracle circuits constitute the dominant contribution to the gate count~\cite{Scherer2017}. The loading of classical data imposes a further cost. Explicit constructions for block-encoding a dense matrix show that a reduction in circuit depth requires a corresponding increase in the number of qubits, so that data access is subject to a trade-off between depth and width~\cite{Clader2023}. The practical cost of a quantum algorithm is therefore governed less by its query complexity than by how its oracles and data access are implemented.

The same considerations apply to the quantum pathwise Lasso. Its gate cost depends on how the data are loaded, how the arithmetic is made reversible, and how numbers are represented at finite precision~\cite{Aaronson2015,Jaques2023,DiMatteo2020}. These overheads can readily offset the quadratic speedup offered by the quantum algorithms~\cite{Babbush2021}. Finite precision affects correctness as well as cost, since rounding errors can alter the ordering or admissibility of joining candidates and thereby change the Lasso path.

This paper investigates the gate-level implementation, numerical reliability, and data-access costs of the quantum pathwise Lasso, summarised in Fig.~\ref{fig:overview}. We make three contributions.
\begin{enumerate}
    \item \textbf{Gate-level implementation.} We construct reversible implementations of the exact and approximate selectors. We test the exact selector with full adaptive simulations against a fixed-point emulator, and the approximate selector with structured paths and component tests.
    \item \textbf{Finite-precision analysis.} We analyse errors from data quantisation and admission-bound rounding separately, and use exact rational arithmetic for admission comparisons. In the worst-case encoding regime considered here, the sufficient precision bound and the worst-case lower bound differ by five fractional bits. We show how the required precision affects the arithmetic gate count.
    \item \textbf{Data access and resource cost.} We evaluate coherent lookup circuits, compare arithmetic implementations, and use the dequantised classical algorithm of Doriguello \textit{et~al.} (their Algorithm~4) as a baseline. With the row count, precision, and confidence fixed, the full search on the uncompressed tree circuit costs $\Theta(D^{3/2})$ gates, compared with $\Theta(D)$ for a classical scan, where $D$ is the number of candidates. We also prove that, in the worst case, exact selection with any stateless, measurement-free circuit for row lookup requires $\tilde\Omega(D^{3/2})$ gates.
\end{enumerate}

The term \emph{exact selector} refers to exact comparison of the encoded candidates, conditional on successful quantum search. The approximate-selector guarantees additionally require valid incoherence and overlap bounds.

Section~\ref{sec:background} introduces the pathwise problem and relevant quantum primitives. Section~\ref{sec:architecture} describes the circuits and controller interfaces. Section~\ref{sec:theory} establishes their numerical and resource guarantees. Sections~\ref{sec:methods} and~\ref{sec:results} give the experimental protocol and evidence, respectively. The appendices give the original algorithms and detailed proofs.

\section{Background and Related Work}\label{sec:background}

\subsection{Lasso, LARS, and the pathwise joining problem}
For a design matrix $X\in\mathbb{R}^{n\times d}$, response $y\in\mathbb{R}^n$, and regularisation parameter $\lambda\geq0$, the Lasso solves~\cite{Tibshirani1996}
\begin{equation}\label{eq:lasso-objective}
    \widehat{\beta}(\lambda)\in\operatorname*{arg\,min}_{\beta\in\mathbb{R}^d}\left\{\frac{1}{2}\lVert y-X\beta\rVert_2^2+\lambda\lVert\beta\rVert_1\right\}.
\end{equation}
For notational simplicity, we fix the intercept at zero.  As $\lambda$ decreases, homotopy methods and least-angle regression (LARS) follow a piecewise-linear solution path with entry and drop events~\cite{Osborne2000,Efron2004}. The path starts at the knot $\lambda_0=\max_i|X_i^{\mathsf T}y|$, the smallest value of $\lambda$ at which the zero vector is optimal.

Let $A$ be the active set on a path segment and $I=A^c$ the inactive set. Let $u=y-X\beta$ be the residual. At a Lasso solution, the
Karush--Kuhn--Tucker (KKT) conditions hold for every feature $i$:
\begin{equation}
\begin{cases}
X_i^{\mathsf T}u=\lambda\operatorname{sgn}(\beta_i),
 & \beta_i\ne0,\\
|X_i^{\mathsf T}u|\le\lambda,
 & \beta_i=0.
\end{cases}
\end{equation}
Thus an active feature has residual correlation exactly $\pm\lambda$, while an inactive feature has residual correlation of magnitude at most $\lambda$ and can stay at zero.

On a segment with full-rank $X_A$ and fixed active signs
$\eta\in\{-1,+1\}^{|A|}$, solving the active equalities gives
\begin{equation}\label{eq:path-direction}
    \beta_A(\lambda)=\mu-\lambda\theta,\quad
    \mu=X_A^+y,\quad
    \theta=(X_A^{\mathsf T}X_A)^{-1}\eta .
\end{equation}
The residual is therefore affine in $\lambda$,
\begin{equation}
    y-X_A\beta_A(\lambda)=r+\lambda s,\quad
    r=y-X_A\mu,\quad s=X_A\theta .
\end{equation}
For an inactive feature $i\in I$, this gives residual correlation
$a_i+\lambda b_i$, where $a_i=X_i^{\mathsf T}r$ and
$b_i=X_i^{\mathsf T}s$. A candidate joining time is a value of
$\lambda$ at which this correlation reaches either boundary. Solving
$a_i+\lambda b_i=\sigma\lambda$ gives
\begin{equation}
\label{eq:joining-time}
    \lambda_{i,\sigma}=\frac{a_i}{\sigma-b_i},\qquad \sigma\in\{-1,+1\}.
\end{equation}
A joining time must lie in $(0,\lambda_t)$, where $\lambda_t$ is the current knot. Each feature has two branches, $\sigma=+1$ and $\sigma=-1$. If $b_i$ equals $\sigma$, that branch has a zero denominator in~\eqref{eq:joining-time} and is skipped. Because the path follows decreasing $\lambda$, the largest admissible joining time is the first boundary hit if the active set stays fixed.

An active coefficient can also reach zero at $\lambda=\mu_j/\theta_j$
when $\theta_j\ne0$ and the value lies in the same interval. Under the
regularity and nondegeneracy conditions for this path representation, the
next event is the largest admissible joining or crossing value~\cite{Efron2004}.
The quantum selector searches for the joining candidate. The classical
controller checks crossings, chooses the next event, and updates the
active set before recomputing the candidate values.

\subsection{Original quantum LARS algorithms}\label{sec:original-algorithms}

Both algorithms of Doriguello \textit{et al.} update the Lasso path by
comparing the next coefficient crossing with a candidate joining event.
Algorithm~2 computes the active direction from the signs of the active
correlations and uses D\"urr--H\o{}yer minimum finding to identify the best
joining feature. Algorithm~3 instead uses the active correlations divided by the
current knot as its direction. It estimates joining values by amplitude estimation and uses
approximate minimum finding to select a near-best feature. Its controller
rescales that feature's joining value and caps the next knot at the current
one~\cite[Secs.~4.1--4.2]{Doriguello2025}.

Appendices~\ref{app:original-algorithm2} and~\ref{app:original-algorithm3}
give the full published procedures in pseudocode, and Section~\ref{sec:architecture} describes their gate-level implementations.
Appendix~\ref{app:algo4}
gives the pseudocode for the dequantised classical baseline.

Other quantum regression algorithms address least-squares prediction and $\ell_2$-regularised least squares~\cite{Schuld2016,Chakraborty2023}. They solve different problems from tracing the sparse Lasso path.

\subsection{Classical scan cost and Dürr--Høyer minimum finding}
At each path step, a direct joining scan computes $a_i$ and $b_i$ for each inactive feature. Each candidate requires inner products over the $n$ observations, and the scan is repeated at successive path events. This repeated joining search is the part considered for quantum acceleration.

It is useful to distinguish candidate-oracle queries from matrix-entry queries. A candidate-oracle call evaluates the addressed feature coherently, including when the address is in superposition; one such call may itself access multiple entries of $X$. The adaptive minimum-finding procedure of D\"urr and H\o{}yer updates a classical incumbent by using Grover search to measure a better candidate~\cite{Durr1996,Grover1996}. Because the number of improving candidates is unknown, each search step uses the randomised schedule of Boyer \textit{et al.}~\cite{Boyer1998}, which finds a marked item with $O(\sqrt{N/t})$ expected queries when $t$ of $N$ items are marked. For $|I|$ candidates, D\"urr--H\o{}yer minimum finding has bounded-error quantum query dependence $\widetilde O(\sqrt{|I|})$\footnote{Logarithmic confidence factors are suppressed.}, compared with $O(|I|)$ classical candidate queries. 

For the pathwise Lasso, the ordering is chosen to find the largest admissible joining value. Let $\tau$ be the current lower search threshold, and let $\lambda_t$ be the current path knot. Define the admissible improving sign branches by
\begin{equation}
\begin{aligned}
    \mathcal{S}_\tau(i)=\{\sigma\in\{-1,+1\}:\;&\sigma-b_i\ne0,\\
    &0<\lambda_{i,\sigma}<\lambda_t,\quad \lambda_{i,\sigma}>\tau\},\\
    m_\tau(i)&=\mathbf{1}\!\left[\mathcal{S}_\tau(i)\ne\varnothing\right].
\end{aligned}
\end{equation}
Here $m_\tau(i)$ equals one when feature $i$ has an admissible joining value above $\tau$, and zero otherwise. The phase oracle is
\begin{equation}
    U_{\mathrm{join}}\lvert i\rangle=(-1)^{m_\tau(i)}\lvert i\rangle .
\end{equation}
The oracle $U_{\mathrm{join}}$ flips the phase of marked feature states for Grover search. The nonzero-denominator condition excludes undefined joining values, and both sign branches are checked. The phase oracle computes the joining quantities and comparison flag, applies the phase mark, and then uncomputes its workspace. During adaptive search, a separate value-read circuit measures the selected address's accumulators to update the incumbent as a rational number. Thus the search uses $\widetilde O(\sqrt{|I|})$ candidate-oracle queries. If each candidate evaluation uses $O(n)$ matrix-entry queries, this corresponds to $\widetilde O(n\sqrt{|I|})$ matrix-entry queries~\cite{Doriguello2025}.

\subsection{Amplitude estimation and approximate minimum finding}
Quantum amplitude estimation (QAE) estimates a marked-outcome probability to additive error $\eta_{\rm QAE}$ using $O(1/\eta_{\rm QAE})$ applications of the state-preparation unitary and its inverse. Independent sampling has $O(1/\eta_{\rm QAE}^2)$ dependence~\cite{Brassard2002}.

Algorithm~3 estimates $a_i$ and $b_i$ to approximate the sign-consistent joining value; its exact-data expression is
\begin{equation}
    J_i=\frac{|a_i|}{1-\operatorname{sgn}(a_i)b_i}.\label{eq:sign-consistent-join}
\end{equation}
For $a_i\ne0$, this is the $\sigma=\operatorname{sgn}(a_i)$ branch of the two-branch value $a_i/(\sigma-b_i)$; set the value to zero when $a_i=0$. Algorithm~3 searches these sign-consistent values and caps its rescaled next knot at $\lambda_t$. Its controller therefore differs from Algorithm~2's strict interval test, as specified in Section~\ref{sec:approximate}.

Under Algorithm~3's incoherence condition $\|X_A^+X_{A^c}\|_1\leq\alpha_A<1$ and its approximate-KKT condition with parameter $\epsilon$, the denominator $1-\operatorname{sgn}(a_i)b_i$ is positive for an inactive feature. The derivation is given in Section~\ref{sec:approximate}. Here the approximate-KKT parameter is the same $\epsilon$ that appears in the joining-value approximation guarantee in Doriguello \textit{et al.}~\cite{Doriguello2025}.

The approximate selector can accept a feature whose joining value is close to the maximum. Appendix~\ref{app:original-algorithm3} gives the selection rule.
The source path guarantee assumes the required incoherence condition uniformly over active sets up to the prescribed size, rather than checking only the sets visited by one run. Section~\ref{sec:theory} gives the error contract under which our coherent selector meets this one-event criterion. The controller's conversion from the selected value to a knot is specified in Section~\ref{sec:approximate}.

The approximate minimum-finding routine comes from Chen and de Wolf~\cite{ChenDeWolf2023}, who introduced it for quantum algorithms for norm-constrained linear regression. Their Lasso algorithm uses Frank--Wolfe optimisation, which is distinct from pathwise LARS.

\subsection{Coherent data access: KP trees, QROM, and QROAM}
The query bounds presume coherent access to matrix entries or state-preparation routines. In a quantum random-access memory (QRAM) model, an address register may be in a superposition, and a coherent memory query returns the data word associated with each address while preserving the address register~\cite{Giovannetti2008}. Such a query is an access-model operation; its cost does not by itself specify how the memory is built, routed, or implemented in gates. Analyses based on idealised QRAM therefore separate query complexity from the resources required to realise the memory and its access operations~\cite{Aaronson2015,DiMatteo2020,Jaques2023}.

Kerenidis and Prakash introduced a binary-tree data structure for quantum recommendation systems~\cite{KerenidisPrakash2017}. Each row tree stores squared entry magnitudes and signs at its leaves, and subtree sums of squared magnitudes at its internal nodes. These sums set the angles of conditional rotations that prepare a norm-weighted row state. Our circuits use the same tree routing and conditional rotations, compiling the table values and rotation angles into a fixed reversible circuit, and we count the gates needed to implement each access.

Quantum read-only memory (QROM) starts from a classical read-only table and implements its lookup as a reversible circuit. For a table $T$, the lookup has the form
\begin{equation}\label{eq:lookup}
    U_T\lvert j\rangle\lvert z\rangle=\lvert j\rangle\lvert z\oplus T_j\rangle .
\end{equation}
The lookup acts coherently on superpositions of addresses and can be reversed to clear the output register. Unary iteration is one circuit technique for implementing such indexed access. 

QROAM is a circuit-level approach to implement lookup by grouping table entries into blocks to trade gates for extra qubits~\cite{Babbush2018,Berry2019, Low2024}. Section~\ref{sec:resource-model} gives the cost models we use for these alternatives.

\subsection{Reversible arithmetic and quantum resource estimation}
A coherent joining oracle computes each candidate's joining quantities into temporary registers, uses them in a comparison and phase mark, and then uncomputes them. Uncomputation restores the temporary workspace and prevents candidate-dependent arithmetic data from remaining entangled with the feature register. Reversible additions and controlled operations are established circuit tools~\cite{Barenco1995,Gidney2018}. Their decompositions trade gate counts, depth, and ancilla use and are distinct logical resources which do not specify fault-tolerant hardware cost or runtime by themselves~\cite{Jones2013,Gidney2018}.

Quantum resource-estimation studies motivate accounting for logical gates, qubits, and circuit depth in addition to oracle query calls~\cite{Babbush2018,Babbush2021,DiMatteo2020}. Our estimates count the gates of the circuits we build under stated lookup models. The row-lookup lower bound uses the quantum adversary method and its composition theorems~\cite{Ambainis2002,Hoyer2007,Lee2011}.

\section{Quantum Implementation Architecture}\label{sec:architecture}

\begin{figure*}[t]
\centering
\resizebox{\textwidth}{!}{
\begin{tikzpicture}[
  font=\small, >=Stealth,
  cbox/.style={draw=black!55, fill=black!4, rounded corners=2pt, align=left, inner sep=5pt, text width=5.4cm},
  qbox/.style={draw=qblue, fill=qblue!7, rounded corners=2pt, align=left, inner sep=5pt, text width=7.4cm},
  lab/.style={font=\footnotesize\itshape, text=black!60},
  flow/.style={->, thick, black!70}]
\node[cbox] (ctrl) {\textbf{Classical LARS controller}\\[2pt]
  active set $A$, signs, incremental inverse-Gram update\\
  direction $r=y-X_A\mu$,\; $s=X_A\theta$\\
  current knot $\lambda_t$, previous threshold $\tau$};
\node[cbox, below=8mm of ctrl] (enc) {\textbf{Fixed-point encoding}\\[2pt]
  $\tilde X_{ki},\tilde r_k,\tilde s_k=\mathrm{round}(2^f\,\cdot)$, width $w$\\
  $L=\lceil2^g\lambda_t\rceil$ (or exact rational $2^g\lambda_t$),\; $T=\mathrm{round}(2^g\tau)$\\
  per-row tables $X^{(k)}$;\; tables $r$, $s$};
\draw[flow] (ctrl) -- (enc);
\node[qbox, right=22mm of ctrl.north east, anchor=north west] (trial) {\textbf{1. Trial}\\[2pt]
  draw $j\sim U\{0,\dots,\lceil m\rceil-1\}$; apply $j$ Grover iterates\\
  $G=\mathrm{Diffuser}\cdot\Ujoin(T,L,p/q)$, each acting on\\ all candidate features in superposition; measure feature $i$};
\node[qbox, below=5mm of trial] (read) {\textbf{2. Value read}\\[2pt]
    run the correlation subcircuit of $\Ujoin$ on $\lvert i\rangle$; measure $A_i$ and $B_i$};
\node[qbox, below=5mm of read] (inc) {\textbf{3. Exact-rational incumbent}\\[2pt]
      if the larger admissible branch has $p/q<A_i/(2^gD_{i,\sigma})<\bar\lambda_t$: update $p/q$, reset $m$\\
  else $m\leftarrow\min(\tfrac87m,\sqrt N)$};
\draw[flow] (trial) -- (read);
\draw[flow] (read) -- (inc);
\draw[flow] (inc.east) -- ++(4mm,0) |- node[pos=0.25, right=3pt, lab, align=left] (budget) {prescribed\\search budget\\spent} (trial.east);
\begin{scope}[on background layer]
\node[draw=qblue, dashed, rounded corners=3pt, fit=(trial)(read)(inc)(budget), inner xsep=4pt, inner ysep=4pt, xshift=3mm, minimum width=8.6cm,
      label={[font=\small\bfseries, text=qblue]above:Quantum selector (adaptive Dürr--Høyer)}] (qfit) {};
\end{scope}
\draw[flow] (enc.east) -- node[above, lab]{tables, $T$, $L$} (enc.east -| qfit.west);
\draw[flow] (qfit.west |- ctrl.east) -- node[above, lab]{$i^\star$, $\sigma^\star$} (ctrl.east);
\end{tikzpicture}}
\caption{One joining step in Algorithm~2. The controller supplies the current path data and bounds, and the adaptive selector returns a measured candidate and updates its incumbent. Coefficient and crossing updates remain classical. The oracle compares against the represented knot $\bar\lambda_t$, which is $L/2^g$ in grid mode and $\lambda_t$ in exact-rational mode. Branches with $D_{i,\sigma}=0$ are never admissible.}
\label{fig:arch-system}
\end{figure*}
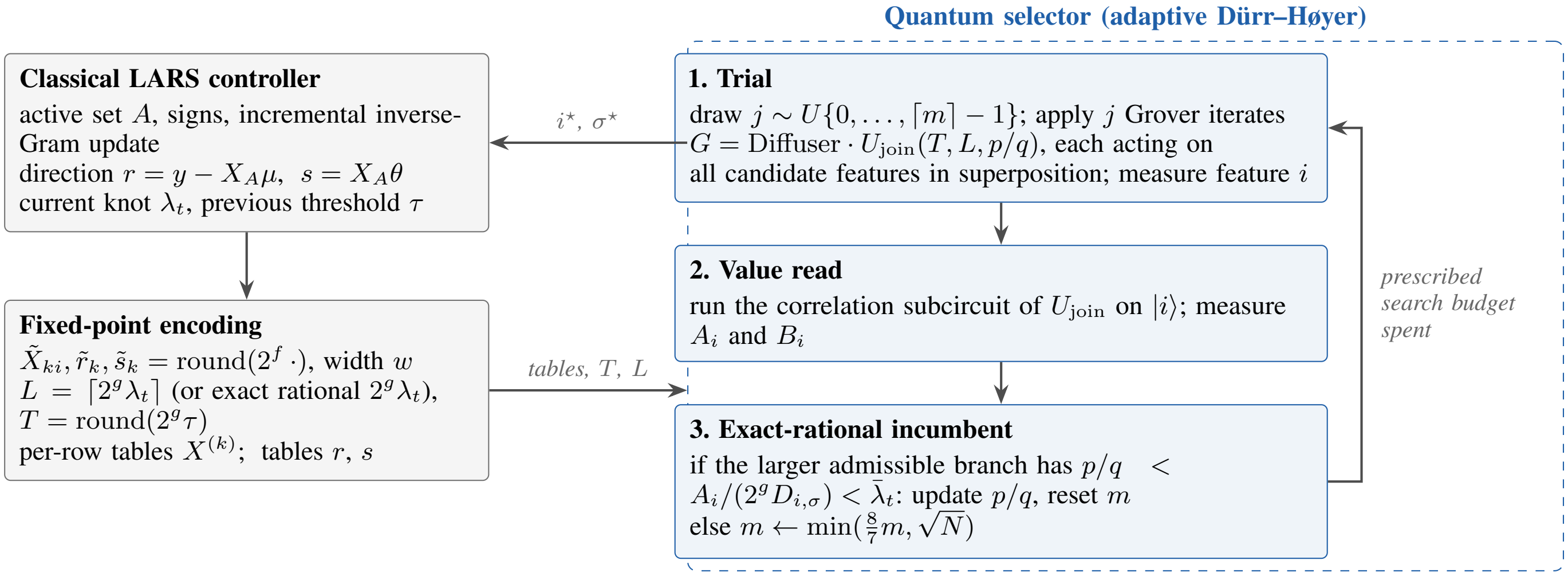

Each path iteration advances to the next event, at which either an inactive feature joins or an active coefficient crosses. The classical controller computes the active-set fit, path direction, and crossing candidates. It sends the current residual, direction, knot, and encoded design data to a quantum selector. The selector returns a joining feature and value; the controller then updates the coefficients and active set. Figure~\ref{fig:arch-system} shows this division of work for Algorithm~2.

\subsection{Classical controller and quantum selector}
The classical controller retains the state needed to continue the path: active set $A$, coefficient signs, current knot $\lambda_t$, residual $r$, and direction $s$. It computes crossings classically and compares the largest admissible crossing value with the joining value returned by the selector. Quantum computation is used to search for a joining feature. Algorithm~2 and Algorithm~3 share this controller-selector interface, but differ in their quantum circuits. Algorithm~2 coherently evaluates encoded joining candidates, whereas Algorithm~3 coherently estimates correlations and then uses approximate minimum finding. Thus Algorithm~3 is not obtained merely by replacing the minimum-finding subroutine inside Algorithm~2.

The search procedures count calls to their candidate oracle. Each call acts coherently on the feature address and may contain multiple data lookups. A matrix-entry query returns one encoded entry $\widetilde X_{ki}$ of the design matrix, and a vector-entry query returns one entry $\widetilde r_k$ or $\widetilde s_k$ of a path vector. A single candidate-oracle call therefore contains many matrix- and vector-entry queries. 

\subsection{Overview of the exact joining selector}
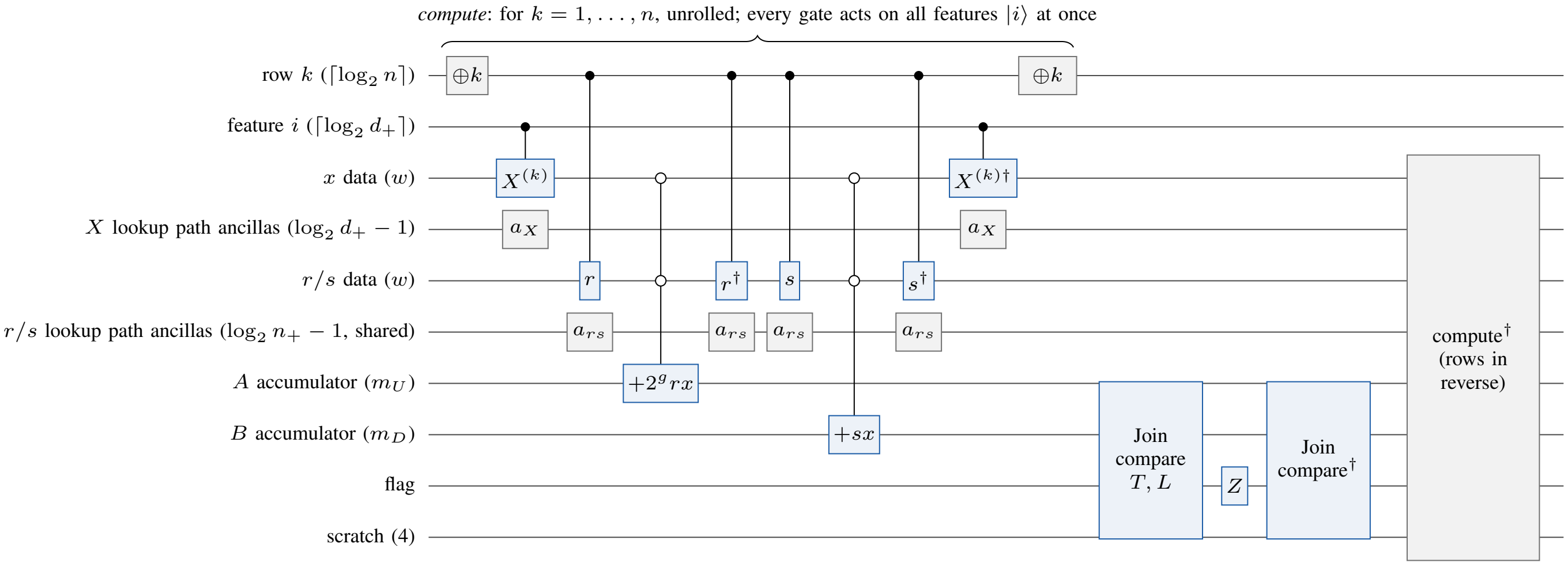
\begin{figure*}[t]
\centering
\resizebox{\textwidth}{!}{
\begin{tikzpicture}[
  font=\scriptsize, >=Stealth, x=0.78cm, y=0.62cm,
  g/.style={draw=qblue, fill=qblue!8, minimum height=0.46cm, inner sep=1.5pt, align=center},
  gc/.style={draw=black!55, fill=black!5, minimum height=0.46cm, inner sep=1.5pt, align=center},
  dot/.style={circle, fill=black, inner sep=0pt, minimum size=3.2pt},
  odot/.style={circle, draw=black, fill=white, inner sep=0pt, minimum size=3.6pt}]
\def\yrow{9}\def\yfeat{8}\def\yx{7}\def\yxa{6}\def\yrs{5}\def\yrsa{4}\def\ya{3}\def\yb{2}\def\yflag{1}\def\yscr{0}
\foreach \y/\l in {\yrow/{row $k$ ($\lceil\log_2 n\rceil$)},\yfeat/{feature $i$ ($\lceil\log_2 d_+\rceil$)},\yx/{$x$ data ($w$)},\yxa/{$X$ lookup path ancillas ($\log_2 d_+-1$)},\yrs/{$r/s$ data ($w$)},\yrsa/{$r/s$ lookup path ancillas ($\log_2 n_+-1$, shared)},\ya/{$A$ accumulator ($m_U$)},\yb/{$B$ accumulator ($m_D$)},\yflag/{flag},\yscr/{scratch (4)}}{
  \draw[black!70] (0,\y) -- (17.6,\y);
  \node[anchor=east, align=right] at (-0.05,\y) {\l};}
\node[gc, minimum width=0.5cm] at (0.6,\yrow) {$\oplus k$};
\draw (1.5,\yfeat) -- (1.5,\yx); \node[dot] at (1.5,\yfeat) {}; \node[g] at (1.5,\yx) {$X^{(k)}$};
\node[gc, minimum width=0.55cm] at (1.5,\yxa) {$a_X$};
\draw (2.5,\yrow) -- (2.5,\yrs); \node[dot] at (2.5,\yrow) {}; \node[g] at (2.5,\yrs) {$r$};
\node[gc, minimum width=0.55cm] at (2.5,\yrsa) {$a_{rs}$};
\draw (3.6,\yx) -- (3.6,\ya); \node[odot] at (3.6,\yx) {}; \node[odot] at (3.6,\yrs) {}; \node[g] at (3.6,\ya) {$+2^g r x$};
\draw (4.7,\yrow) -- (4.7,\yrs); \node[dot] at (4.7,\yrow) {}; \node[g] at (4.7,\yrs) {$r^\dagger$};
\node[gc, minimum width=0.55cm] at (4.7,\yrsa) {$a_{rs}$};
\draw (5.6,\yrow) -- (5.6,\yrs); \node[dot] at (5.6,\yrow) {}; \node[g] at (5.6,\yrs) {$s$};
\node[gc, minimum width=0.55cm] at (5.6,\yrsa) {$a_{rs}$};
\draw (6.6,\yx) -- (6.6,\yb); \node[odot] at (6.6,\yx) {}; \node[odot] at (6.6,\yrs) {}; \node[g] at (6.6,\yb) {$+s x$};
\draw (7.6,\yrow) -- (7.6,\yrs); \node[dot] at (7.6,\yrow) {}; \node[g] at (7.6,\yrs) {$s^\dagger$};
\node[gc, minimum width=0.55cm] at (7.6,\yrsa) {$a_{rs}$};
\draw (8.6,\yfeat) -- (8.6,\yx); \node[dot] at (8.6,\yfeat) {}; \node[g] at (8.6,\yx) {$X^{(k)\dagger}$};
\node[gc, minimum width=0.55cm] at (8.6,\yxa) {$a_X$};
\node[gc, minimum width=0.7cm] at (9.6,\yrow) {$\oplus k$};
\draw[decorate, decoration={brace, amplitude=4pt}] (0.2,9.55) -- node[above=4pt, align=center]{\emph{compute}: for $k=1,\dots,n$, unrolled; every gate acts on all features $\lvert i\rangle$ at once} (10.0,9.55);
\node[g, minimum height=1.9cm, minimum width=1.25cm, align=center] at (11.2,1.5) {Join\\compare\\$T,L$};
\node[g] at (12.5,\yflag) {$Z$};
\node[g, minimum height=1.9cm, minimum width=1.25cm, align=center] at (13.8,1.5) {Join\\compare$^\dagger$};
\node[gc, minimum height=4.9cm, minimum width=1.6cm, align=center] at (16.2,3.5) {compute$^\dagger$\\(rows in\\reverse)};
\end{tikzpicture}}
\caption{Register-level view of the exact joining oracle. Row lookups and multiply--accumulate operations compute the candidate correlations, the comparator marks improving addresses, and inverse operations restore the workspace. Open circles mark the data registers that each operation reads. The comparator shown uses the grid bounds $T$ and $L$, and adaptive search uses the exact-rational version described in Section~\ref{sec:comparator}.}
\label{fig:arch-ujoin}
\end{figure*}

For each feature address in superposition, the exact selector obtains the encoded correlations, checks whether either sign branch is an admissible improvement, marks improving addresses, and erases its temporary computation. Dürr--Høyer search repeatedly applies this phase oracle, measures an improving feature, and updates a classical incumbent. Figure~\ref{fig:arch-ujoin} shows the four oracle operations.

First, row-wise lookup loads the entries needed for the residual and direction correlations. Second, reversible multiply--accumulate steps form those correlations in integer registers. Third, a division-free comparator checks both joining branches against the incumbent and current-knot bounds. Finally, the oracle applies a phase flip to improving addresses and runs the comparator and arithmetic backwards. Uncomputation restores the data and workspace, allowing the same oracle to act coherently in later search iterations.

\subsection{Data encoding and coherent lookup}
The circuit represents each real-valued input using a fixed-point signed integer. A value $z$ is encoded as the signed integer $\widetilde z=\operatorname{round}(2^f z)$ in a $w$-bit two's-complement word. The scale $S=2^f$ converts between the integer representation and real-valued units: $\widetilde z/S$ approximates $z$, with a quantisation step of $1/S$. Thus $f$ controls data precision. Admission bounds have a separate precision $g$, so increasing $f$ does not refine the grid used to decide whether a candidate lies below the current knot.

Lookup uses the reversible operation in~\eqref{eq:lookup}, preserving each feature address while writing its encoded word. Applying the same lookup again clears that word.

Doriguello \textit{et al.} model $X$ as a QROM and the residual and direction vectors as QRAM-backed KP-tree lookups. Our KP-tree backend realises these coherent value reads with a reversible binary-tree lookup~\cite{Doriguello2025,KerenidisPrakash2017}. In the matrix multiply--accumulate, rows are processed in sequence, so each lookup fixes the row while the feature address remains in superposition. The default circuit also looks up the row-vector values; the efficient-arithmetic variant folds these known values into its arithmetic. Each lookup is reversed after use to clear its temporary registers. The circuit therefore implements the same value-read operation with explicit routing gates, whose costs are included.

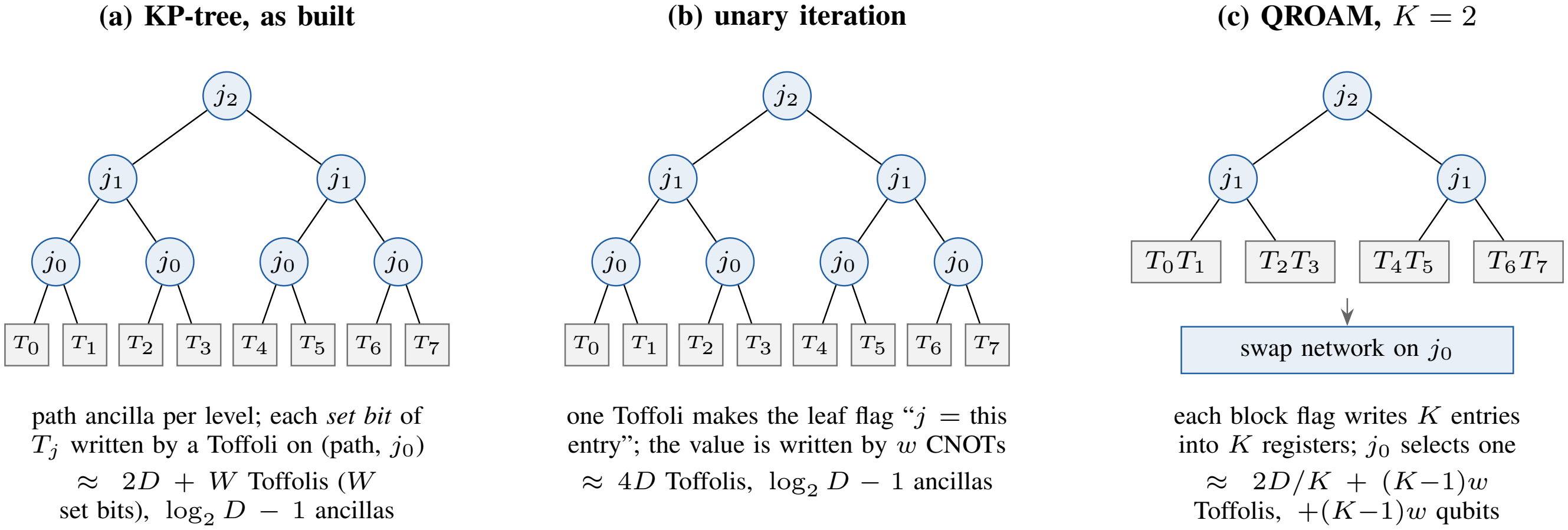
\begin{figure*}[t]
\centering
\resizebox{\textwidth}{!}{
\begin{tikzpicture}[
  font=\scriptsize, >=Stealth,
  level distance=8mm,
  level 1/.style={sibling distance=22mm},
  level 2/.style={sibling distance=11mm},
  level 3/.style={sibling distance=5.6mm},
  every node/.style={inner sep=1pt},
  nd/.style={circle, draw=qblue, fill=qblue!10, minimum size=4.6mm},
  lf/.style={rectangle, draw=black!55, fill=black!5, minimum width=4.2mm, minimum height=4mm, font=\tiny},
  blk/.style={rectangle, draw=black!55, fill=black!5, minimum width=8.6mm, minimum height=4mm},
  ttl/.style={font=\footnotesize\bfseries, align=center},
  note/.style={align=center, text width=4.6cm, anchor=north}]
\begin{scope}
\node[ttl] at (0,0.75) {(a) KP-tree, as built};
\node[nd] {$j_2$}
  child {node[nd] {$j_1$} child {node[nd] {$j_0$} child {node[lf]{$T_0$}} child {node[lf]{$T_1$}}}
                           child {node[nd] {$j_0$} child {node[lf]{$T_2$}} child {node[lf]{$T_3$}}}}
  child {node[nd] {$j_1$} child {node[nd] {$j_0$} child {node[lf]{$T_4$}} child {node[lf]{$T_5$}}}
                           child {node[nd] {$j_0$} child {node[lf]{$T_6$}} child {node[lf]{$T_7$}}}};
\node[note] at (0,-2.95) {path ancilla per level; each \emph{set bit} of $T_j$ written by a Toffoli on (path, $j_0$)\\[2pt]
    $\approx 2D + W$ Toffolis ($W$ set bits),\; $\log_2 D-1$ ancillas};
\end{scope}
\begin{scope}[xshift=5.4cm]
\node[ttl] at (0,0.75) {(b) unary iteration};
\node[nd] {$j_2$}
  child {node[nd] {$j_1$} child {node[nd] {$j_0$} child {node[lf]{$T_0$}} child {node[lf]{$T_1$}}}
                           child {node[nd] {$j_0$} child {node[lf]{$T_2$}} child {node[lf]{$T_3$}}}}
  child {node[nd] {$j_1$} child {node[nd] {$j_0$} child {node[lf]{$T_4$}} child {node[lf]{$T_5$}}}
                           child {node[nd] {$j_0$} child {node[lf]{$T_6$}} child {node[lf]{$T_7$}}}};
\node[note] at (0,-2.95) {one Toffoli makes the leaf flag ``$j=$ this entry''; the value is written by $w$ CNOTs\\[2pt]
  $\approx 4D$ Toffolis,\; $\log_2 D-1$ ancillas};
\end{scope}
\begin{scope}[xshift=10.8cm, level 1/.style={sibling distance=22mm}, level 2/.style={sibling distance=11mm}]
\node[ttl] at (0,0.75) {(c) QROAM, $K=2$};
\node[nd] {$j_2$}
  child {node[nd] {$j_1$} child {node[blk]{$T_0T_1$}} child {node[blk]{$T_2T_3$}}}
  child {node[nd] {$j_1$} child {node[blk]{$T_4T_5$}} child {node[blk]{$T_6T_7$}}};
\node[rectangle, draw=qblue, fill=qblue!10, minimum width=3.2cm, minimum height=4.5mm] (sw) at (0,-2.45) {swap network on $j_0$};
\draw[->, black!60] (0,-1.95) -- (sw.north);
\node[note] at (0,-2.95) {each block flag writes $K$ entries into $K$ registers; $j_0$ selects one\\[2pt]
  $\approx 2D/K + (K{-}1)w$ Toffolis,\; $+(K{-}1)w$ qubits};
\end{scope}
\end{tikzpicture}}
\caption{Lookup schedules for an eight-entry table. Panel (a) is the emitted tree-routing circuit; panels (b) and (c) are analytical schedules for unary iteration and QROAM with $K=2$.}
\label{fig:arch-lookup}
\end{figure*}

Figure~\ref{fig:arch-lookup} contrasts the emitted tree lookup with unary iteration and a QROAM block schedule. These are alternative circuit-level lookup constructions with different gate and workspace costs.

\subsection{Reversible joining-time evaluation}\label{sec:comparator}
At each path step, a joining time must be positive and below the current knot. During minimum finding, the selector also requires it to improve on the best candidate found so far. This incumbent becomes the lower comparison bound, and at the start of the search it is zero. 

\begin{figure*}[t]
\centering
\resizebox{0.85\textwidth}{!}{\input{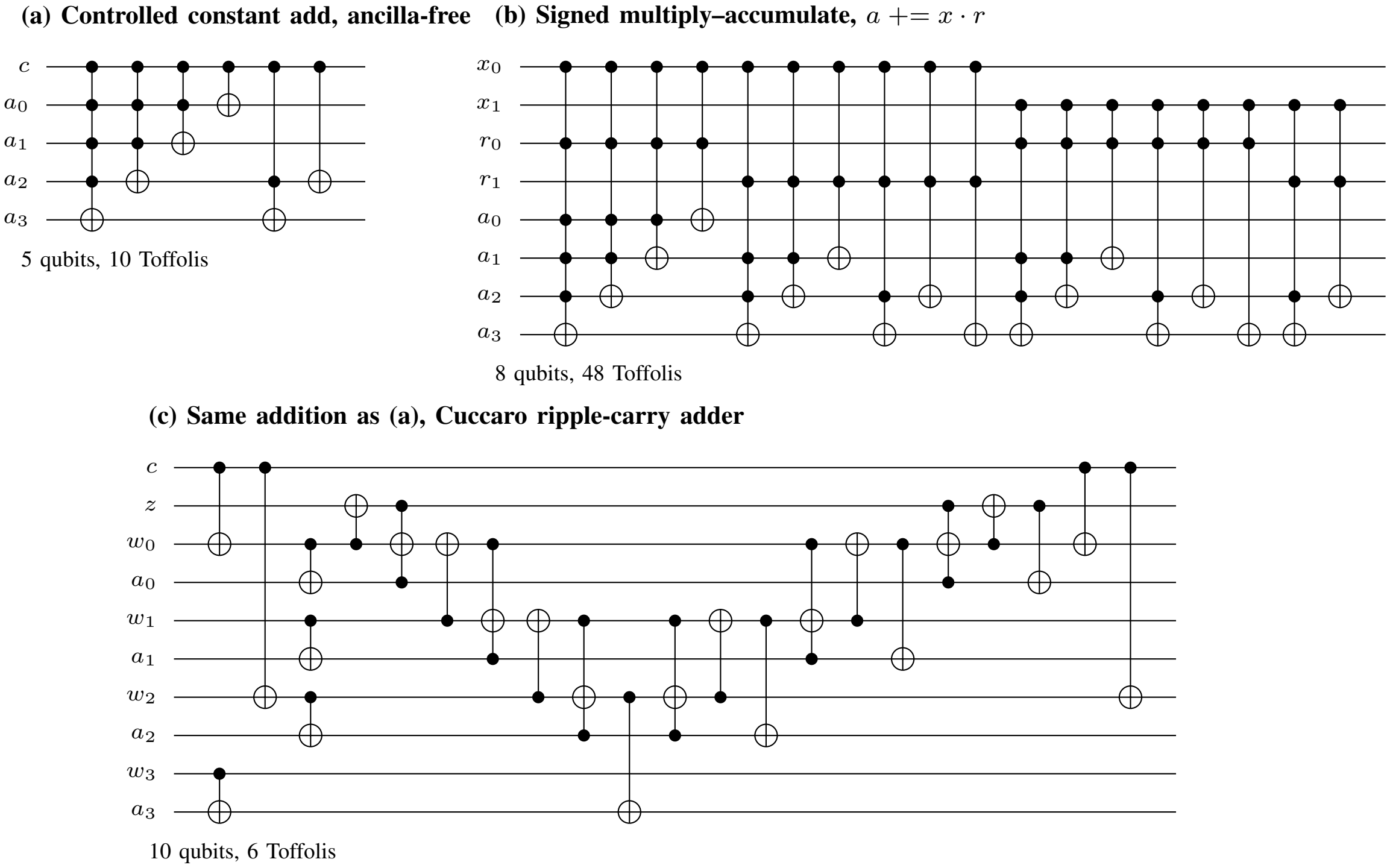}}
\caption{Reversible arithmetic of the joining oracle, as emitted. (a)~Controlled addition of 5 to a 4-bit register using the default cascade of multi-controlled $X$ gates. (b)~Signed multiply--accumulate for 2-bit words, with one controlled constant addition per pair of bits. (c)~The addition in (a) using a Cuccaro ripple-carry adder, with the constant loaded into a clean register $w$ and one carry qubit $z$. Toffoli counts charge a $k$-controlled $X$ as $2k-3$ Toffolis, with decomposition ancillas not counted in the widths (Section~\ref{sec:resource-model}).}
\label{fig:circ-arith}
\end{figure*}

For a feature $i$, the circuit first accumulates its encoded correlation with the residual and with the path direction
\begin{equation}
A_i=2^g\sum_{k=1}^{n}\widetilde r_k\widetilde X_{ki},\qquad
B_i=\sum_{k=1}^{n}\widetilde s_k\widetilde X_{ki}.
\end{equation}
Each term multiplies an encoded residual by an encoded feature value. Both are scaled by $S$, so their product is scaled by $S^2$. Dividing $A_i$ by $2^gS^2$ therefore approximates the residual correlation $a_i=X_i^{\mathsf T}r$; dividing $B_i$ by $S^2$ approximates the direction correlation $b_i=X_i^{\mathsf T}s$. The extra factor $2^g$ in $A_i$ places the numerator on the admission-bound scale. These two correlations determine the joining time. Fig.~\ref{fig:circ-arith}(b) shows one signed product added into an accumulator: each pair of bits contributes one controlled constant addition, whose ancilla-free form is shown in Fig.~\ref{fig:circ-arith}(a).

The Lasso joining rule has two sign branches, indexed by $\sigma\in\{-1,+1\}$. For each branch, the circuit forms an integer denominator and the corresponding encoded joining time
\begin{equation}
D_{i,\sigma}=\sigma S^2-B_i,\qquad
\widetilde\lambda_{i,\sigma}=\frac{A_i}{2^gD_{i,\sigma}}.
\end{equation}
Here $D_{i,\sigma}/S^2$ approximates the real denominator $\sigma-b_i$. The expression is undefined when $D_{i,\sigma}=0$, and the corresponding candidate is rejected. The comparison described below never divides, so it adds no rounding of its own. The data-encoding error comes from quantising the inputs, which perturbs both $A_i$ and $D_{i,\sigma}$ and can shift the joining time. Proposition~\ref{prop:encoding-error} bounds this shift, assuming the true denominators stay away from zero.

Rounding the admission bounds is a second source of error, separate from the data encoding. For any knot, rounding $\lambda_t$ up never excludes a valid join, but can admit a candidate in a window narrower than $2^{-g}$ above the knot (Proposition~\ref{prop:upper-bound-representation}). For the incumbent, which is a lower bound, upward rounding could exclude an improving candidate. The adaptive search avoids this by comparing against the incumbent exactly, as a rational number, and rounds only the knot to the grid.

In the grid-based comparison, these search bounds are stored as integers on the $g$-bit admission grid. $T$ represents the incumbent threshold, floored at zero for the initial search, and $L$ represents the current knot:
\begin{equation}
T=\operatorname{round}\!\left(2^g\max(\tau,0)\right),\qquad
L=\lceil2^g\lambda_t\rceil.
\end{equation}
The rounded incumbent $T$ is used only in the fixed-threshold grid oracle, and adaptive search supplies the incumbent exactly.

The goal is to check whether the encoded joining time lies between these bounds. Since $\widetilde\lambda_{i,\sigma}=A_i/(2^gD_{i,\sigma})$, this is equivalent to checking $T<A_i/D_{i,\sigma}<L$. The factor $2^g$ cancels. The circuit avoids dividing by forming two cross-products,
\begin{equation} \label{eq:cross-products}
U_{i,\sigma}=A_i-TD_{i,\sigma},\qquad
V_{i,\sigma}=A_i-LD_{i,\sigma}
\end{equation}
which test whether the candidate lies between the incumbent and the current knot. With a positive denominator, the lower-bound result must be positive and the upper-bound result negative. With a negative denominator, division reverses both signs, so the required signs reverse too. For a zero denominator, the two required sign conditions cannot hold simultaneously, as shown in Lemma~\ref{lem:comparator}.

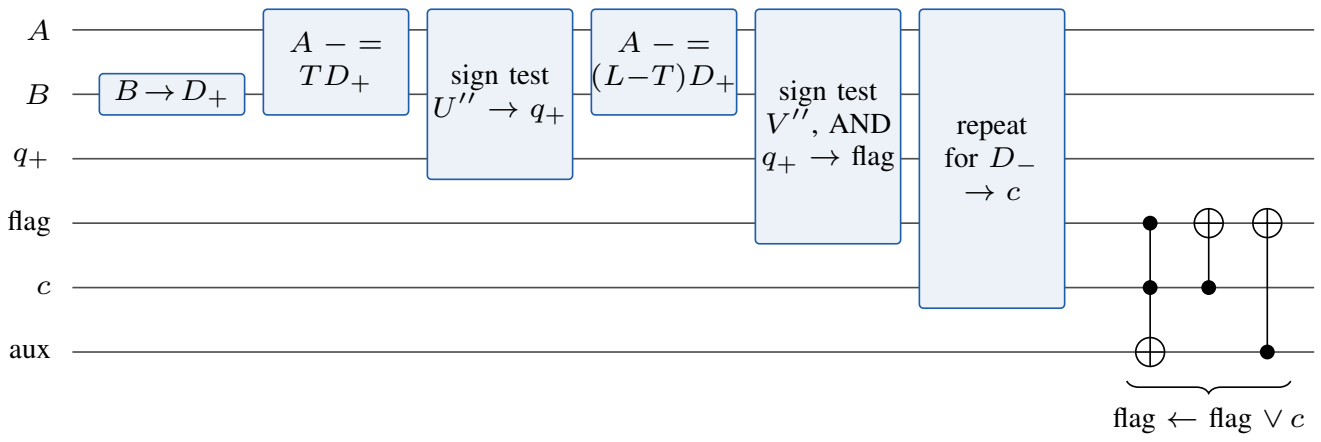
\begin{figure}[t]
\centering
\resizebox{\columnwidth}{!}{
\begin{tikzpicture}[font=\scriptsize, y=0.55cm,
  op/.style={draw=qblue, fill=qblue!8, rounded corners=1pt, inner sep=0pt, align=center},
  tgt/.style={draw,circle,minimum size=7pt,inner sep=0pt,fill=white,path picture={\draw (path picture bounding box.north)--(path picture bounding box.south)(path picture bounding box.west)--(path picture bounding box.east);}}]
\foreach \y/\l in {5/$A$,4/$B$,3/$q_+$,2/flag,1/$c$,0/aux}{\draw[black!70] (0,\y)--(10.6,\y); \node[anchor=east] at (-0.06,\y) {\l};}
\newcommand{\op}[4]{\draw[op] (#1-0.62,#2+0.32) rectangle (#1+0.62,#3-0.32); \node[align=center] at (#1,{(#2+#3)/2}) {#4};}
\op{0.85}{4}{4}{$B\!\to\!D_+$}
\op{2.25}{5}{4}{$A\mathrel{-}{=}$\\$T D_+$}
\op{3.65}{5}{3}{sign test\\$U''\to q_+$}
\op{5.05}{5}{4}{$A\mathrel{-}{=}$\\$(L{-}T)D_+$}
\op{6.45}{5}{2}{sign test\\$V''$, AND\\$q_+\to$ flag}
\op{7.85}{5}{1}{repeat\\for $D_-$\\$\to c$}
\draw (9.2,2)--(9.2,0); \fill (9.2,2) circle (1.8pt); \fill (9.2,1) circle (1.8pt); \node[tgt] at (9.2,0) {};
\draw (9.7,2)--(9.7,1); \fill (9.7,1) circle (1.8pt); \node[tgt] at (9.7,2) {};
\draw (10.2,2)--(10.2,0); \fill (10.2,0) circle (1.8pt); \node[tgt] at (10.2,2) {};
\draw[decorate,decoration={brace,amplitude=3pt,mirror}] (9.0,-0.45)--(10.4,-0.45) node[midway,below=3pt] {flag $\gets$ flag $\vee\, c$};
\end{tikzpicture}}
\caption{Division-free comparator. For each sign branch, the circuit forms the denominator $D_\sigma$ from $B$, subtracts constant multiples of $D_\sigma$ from $A$, and tests the sign bits of the shifted differences. Each sign test removes its strict-comparison offset before the next subtraction, and $A$ is restored at the end of each branch. The two branch flags are combined by OR at gate level (right), with the auxiliary qubit holding their AND. Inverse steps restore $A$, $B$ and the auxiliary qubit.}
\label{fig:circ-comparator}
\end{figure}

The circuit stores signed integers. It implements strict comparisons by shifting an integer boundary by one, converting the test into a sign check. For nonzero denominators, let $s_D$ be the sign bit: it is zero when $D>0$ and one when $D<0$. The circuit uses this bit to select the shifts that turn the lower- and upper-bound tests into sign checks,
\begin{equation}
U''=U-1+s_D,\qquad V''=V-s_D.
\end{equation}
Here $U''$ is the shifted lower-bound difference, and $V''$ is the shifted upper-bound difference. The resulting sign checks for each branch are
\begin{equation}
\begin{cases}
U''\ge0\;\land\;V''<0, & D>0,\\
U''<0\;\land\;V''\ge0, & D<0,\\
\mathrm{FALSE}, & D=0.
\end{cases}
\end{equation}
The circuit combines the two branch flags with OR, so a feature is marked if either branch is admissible. Under the stated assumptions, the sign checks exactly reproduce the interval comparison for the encoded integers. Fig.~\ref{fig:circ-comparator} shows the resulting comparator.

\begin{lemma}[Comparator exactness for encoded data]\label{lem:comparator}
Assume clean initial scratch registers and signed registers wide enough for every reachable accumulator, denominator $D_{i,\sigma}$, cross-product, and strict-comparison offset. 
Then
\begin{enumerate}
 \item[(i)] the grid comparator marks $(i,\sigma)$ if and only if $D_{i,\sigma}\ne0$ and $T/2^g<\widetilde\lambda_{i,\sigma}<L/2^g$;
 \item[(ii)] for bounds $p_\ell/q_\ell$ and $p_u/q_u$ with $q_\ell,q_u>0$, the rational comparator marks $(i,\sigma)$ if and only if $D_{i,\sigma}\ne0$ and $p_\ell/q_\ell<\widetilde\lambda_{i,\sigma}<p_u/q_u$.
\end{enumerate} 
\end{lemma}
\begin{proof}
For $D\ne0$, $T<A/D$ is equivalent to $\operatorname{sgn}(D)(A-TD)>0$, and $A/D<L$ is equivalent to $\operatorname{sgn}(D)(A-LD)<0$. For integers, $x>0$ iff $x-1\ge0$, and $x<0$ iff $x\le-1$. The offsets in $U''$ and $V''$ implement these rewrites for each sign of $D$. If $D=0$, then $s_D=0$, $U''=A-1$, and $V''=A$; the tests require $A\ge1$ and $A<0$ simultaneously, so the flag is false. For a rational bound $p/q$ with $q>0$, cross-multiplying gives the same sign conditions with $qA-p2^gD$ in place of a grid-bound difference. These are integer tests with the same strictness offsets; zero candidate denominators are unmarked. Thus both comparators are exact for their encoded inputs and represented bounds.
\end{proof}

\paragraph{Grid-based comparison}
In grid mode, the circuit rounds both bounds to the $g$-bit grid before applying the sign tests. Lemma~\ref{lem:comparator} shows that the comparison against these rounded bounds is exact, so any admission error comes from the rounding itself, not from the comparator.

\paragraph{Exact-rational comparison}
An exact-rational bound $p/q$ with $q>0$ avoids rounding to the grid. The circuit replaces the grid cross-products in~\eqref{eq:cross-products} with
\begin{equation}
C=qA-p2^gD
\end{equation}
and applies the same sign rule. When $D>0$, the candidate lies above a lower bound if $C$ is positive and below an upper bound if $C$ is negative, and both conditions reverse when $D<0$. The implementation stores incumbents scaled by $2^g$, which is the same comparison in different units. Either bound, or both, can be supplied this way, and Lemma~\ref{lem:comparator}(ii) shows that this comparison is also exact.

The oracle therefore acts as $U_{\rm join}\lvert i,0\rangle=(-1)^{m_\tau(i)}\lvert i,0\rangle$ on each feature address, and by linearity on any superposition of features, with $m_\tau$ evaluated on the encoded inputs and represented bounds.

\subsection{Overview of the approximate joining selector}\label{sec:approximate}
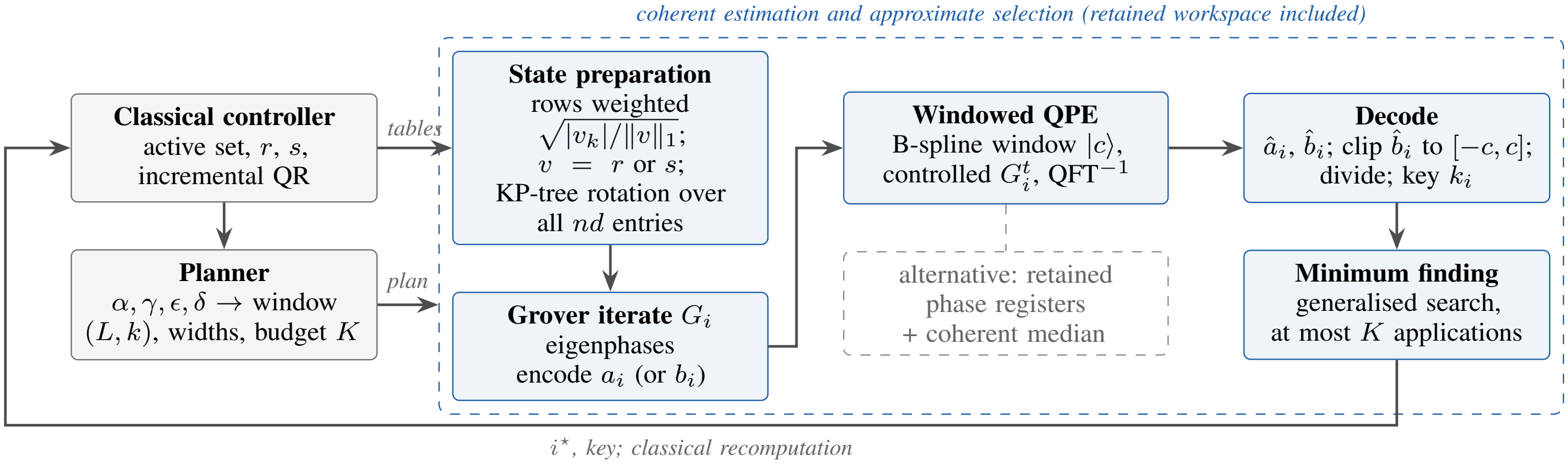
\begin{figure*}[t]
\centering
\resizebox{\textwidth}{!}{
\begin{tikzpicture}[
  font=\footnotesize, >=Stealth, node distance=5mm,
  cbox/.style={draw=black!55, fill=black!4, rounded corners=2pt, align=center, inner sep=4pt},
  qbox/.style={draw=qblue, fill=qblue!7, rounded corners=2pt, align=center, inner sep=4pt},
  alt/.style={draw=black!45, dashed, rounded corners=2pt, align=center, inner sep=4pt, text=black!60},
  flow/.style={->, thick, black!70}, lab/.style={font=\scriptsize\itshape, text=black!60}]
\node[cbox, text width=3.0cm] (ctrl) {\textbf{Classical controller}\\ active set, $r$, $s$,\\ incremental QR};
\node[cbox, text width=3.0cm, below=of ctrl] (plan) {\textbf{Planner}\\ $\alpha,\gamma,\epsilon,\delta$ $\to$ window $(L,k)$, widths, budget $K$};
\node[qbox, text width=3.1cm, right=8mm of ctrl] (amp) {\textbf{State preparation}\\ rows weighted $\sqrt{|v_k|/\|v\|_1}$;\\ $v=r$ or $s$;\\ KP-tree rotation over\\ all $nd$ entries};
\node[qbox, text width=3.1cm, below=of amp] (gi) {\textbf{Grover iterate} $G_i$\\ eigenphases encode $a_i$ (or $b_i$)};
\node[qbox, text width=3.2cm, right=8mm of amp] (win) {\textbf{Windowed QPE}\\ B-spline window $\lvert c\rangle$,\\ controlled $G_i^{t}$, QFT$^{-1}$};
\node[alt, text width=3.2cm, below=of win] (med) {alternative: retained phase registers\\ + coherent median};
\node[qbox, text width=3.0cm, right=8mm of win] (key) {\textbf{Decode}\\ $\hat a_i$, $\hat b_i$; clip $\hat b_i$ to $[-c,c]$;\\ divide; key $k_i$};
\node[qbox, text width=3.0cm, below=of key] (sel) {\textbf{Minimum finding}\\ generalised search,\\ at most $K$ applications};
\draw[flow] (ctrl) -- (plan);
\draw[flow] (ctrl.east) -- node[above, lab]{tables} (ctrl.east -| amp.west);
\draw[flow] (amp) -- (gi);
\draw[flow] (gi.east) -- ++(3mm,0) |- (win.west);
\draw[flow] (win) -- (key);
\draw[black!45, dashed] (win) -- (med);
\draw[flow] (key) -- (sel);

\draw[flow] (sel.south) -- ++(0,-7mm) -| node[pos=0.25, below, lab]{$i^\star$, key; classical recomputation} ([xshift=-7mm]ctrl.west) -- (ctrl.west);
\begin{scope}[on background layer]
\node[draw=qblue, dashed, rounded corners=3pt, fit=(amp)(gi)(win)(key)(sel), inner sep=4pt, name=est,
      label={[font=\scriptsize\itshape, text=qblue]above:coherent estimation and approximate selection (retained workspace included)}] {};
\end{scope}
\draw[flow] (plan.east) -- node[above, lab]{plan} (plan.east -| est.west);
\end{tikzpicture}}
\caption{Algorithm~3 pipeline in the windowed configuration. The original construction uses retained phase registers and coherent median estimation (dashed); the windowed estimator precedes reversible joining-value processing and approximate minimum finding.}
\label{fig:arch-algo3}
\end{figure*}

Algorithm~3 changes how the quantum selector obtains candidate values by estimating them with amplitude estimation instead of computing them exactly. The classical controller still manages the Lasso path, using incremental QR factorisation for the active-set solves. Figure~\ref{fig:arch-algo3} shows the approximate selector from state preparation through classical return.

Sections~\ref{sec:estimation}--\ref{sec:approx-return} describe its three stages.
\subsection{Coherent inner-product estimation}\label{sec:estimation}
In the first stage, Algorithm~3 estimates the residual and direction correlations for a feature. To do so, the circuit prepares an $\ell_1$-weighted superposition of observation indices\footnote{An $\ell_1$-weighted superposition of observation indices is the state \[\sum_{k=1}^{n}\sqrt{|v_k|/\|v\|_1}\,\lvert k\rangle,\] which gives index $k$ with probability $|v_k|/\|v\|_1$ when measured.} and encodes signed data contributions with controlled rotations. For a nonzero vector $v\in\{r,s\}$, set $\nu_v=M_v\|v\|_1$, where $M_v$ is the largest absolute matrix entry used by the preparation (taken over the retained rows when zero-weight rows are removed, and $\|X_I\|_{\max}$ otherwise). The good-outcome probability is $[1+X_i^{\mathsf T}v/\nu_v]/2$. If $\phi$ is a Grover eigenphase, the decoder maps it to $\nu_v[2\sin^2(\pi\phi)-1]$. This periodic function has derivative of magnitude at most $2\pi\nu_v$, so circular phase error at most $1/L$, where $L$ is the phase-estimation window length (Lemma~\ref{lem:window-tail}), contributes correlation error at most $2\pi\nu_v/L$. Zero-norm cases are handled deterministically. Amplitude estimation accesses the preparation circuit and its inverse~\cite{Brassard2002,Doriguello2025}.

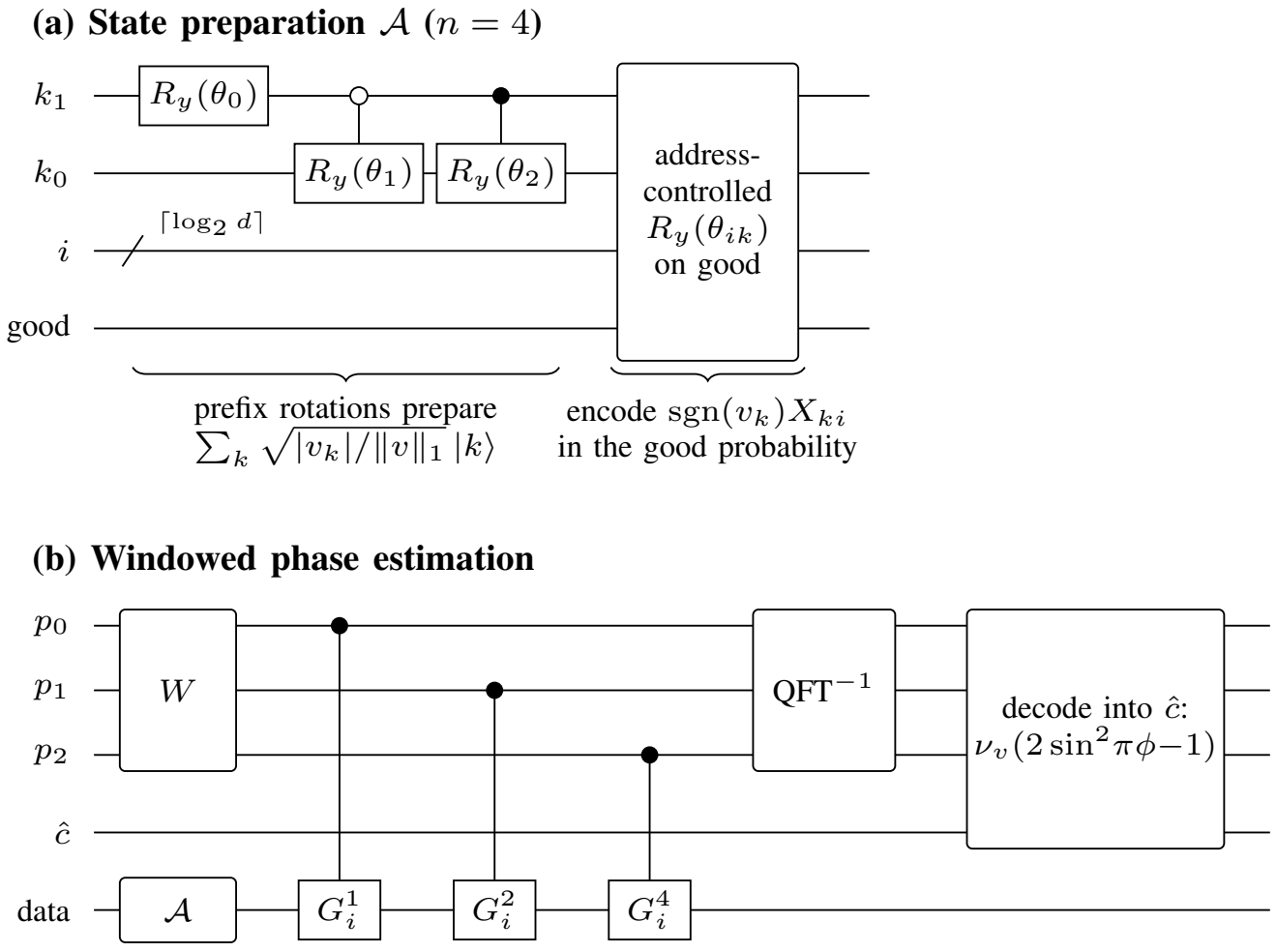
\begin{figure}[t]
\centering
\resizebox{\columnwidth}{!}{
\begin{tikzpicture}[font=\scriptsize,
  tgt/.style={draw,circle,minimum size=7pt,inner sep=0pt,fill=white,path picture={\draw (path picture bounding box.north)--(path picture bounding box.south)(path picture bounding box.west)--(path picture bounding box.east);}},
  gbox/.style={draw,fill=white,minimum height=13pt,minimum width=18pt,inner sep=2pt},
  blk/.style={draw,fill=white,rounded corners=1.2pt,minimum height=#1,minimum width=0.9cm,align=center,inner sep=1.5pt}]
\begin{scope}
\node[anchor=west,font=\footnotesize\bfseries] at (-0.6,0.55) {(a) State preparation $\mathcal A$ ($n=4$)};
\foreach \y/\l in {0/$k_1$,-0.6/$k_0$,-1.2/$i$,-1.8/good}{\draw (0,\y)--(6.0,\y); \node[anchor=east] at (-0.06,\y) {\l};}
\draw (0.22,-1.32)--(0.38,-1.08); \node[font=\tiny,anchor=south west] at (0.36,-1.2) {$\lceil\log_2 d\rceil$};
\node[gbox] at (0.85,0) {$R_y(\theta_0)$};
\draw (2.05,0)--(2.05,-0.6); \filldraw[fill=white] (2.05,0) circle (1.9pt); \node[gbox] at (2.05,-0.6) {$R_y(\theta_1)$};
\draw (3.15,0)--(3.15,-0.6); \fill (3.15,0) circle (1.9pt); \node[gbox] at (3.15,-0.6) {$R_y(\theta_2)$};
\node[blk=2.3cm,minimum width=1.4cm] at (4.75,-0.9) {address-\\controlled\\$R_y(\theta_{ik})$\\on good};
\draw[decorate,decoration={brace,mirror,amplitude=3pt}] (0.3,-2.1)--(3.6,-2.1) node[midway,below=3pt,align=center] {prefix rotations prepare\\$\sum_k\sqrt{|v_k|/\|v\|_1}\,|k\rangle$};
\draw[decorate,decoration={brace,mirror,amplitude=3pt}] (4.0,-2.1)--(5.5,-2.1) node[midway,below=3pt,align=center] {encode $\operatorname{sgn}(v_k)X_{ki}$\\in the good probability};
\end{scope}
\begin{scope}[yshift=-4.1cm]
\node[anchor=west,font=\footnotesize\bfseries] at (-0.6,0.5) {(b) Windowed phase estimation};
\foreach \y/\l in {0/$p_0$,-0.5/$p_1$,-1.0/$p_2$,-1.6/$\hat c$,-2.2/data}{\draw (0,\y)--(9.1,\y); \node[anchor=east] at (-0.06,\y) {\l};}
\node[blk=1.25cm] at (0.65,-0.5) {$W$};
\node[blk=0.5cm] at (0.65,-2.2) {$\mathcal A$};
\foreach \x/\p/\k in {1.9/0/1,3.1/-0.5/2,4.3/-1.0/4}{\draw (\x,\p)--(\x,-2.2); \fill (\x,\p) circle (1.9pt); \node[gbox,fill=white] at (\x,-2.2) {$G_i^{\k}$};}
\node[blk=1.25cm,minimum width=1.1cm] at (5.65,-0.5) {QFT$^{-1}$};
\node[blk=1.85cm,minimum width=1.6cm] at (7.75,-0.8) {decode into $\hat c$:\\$\nu_v(2\sin^2\!\pi\phi{-}1)$};
\end{scope}
\end{tikzpicture}}
\caption{Coherent inner-product estimation of Algorithm~3. (a)~State preparation $\mathcal A$ for $n=4$ observations. Prefix rotations on the row register $k$ prepare the $\ell_1$-weighted observation state. The rotation $R_y(\theta_{ik})$, with $\theta_{ik}=2\arcsin\sqrt{(1+\operatorname{sgn}(v_k)X_{ki}/M_v)/2}$, sets the probability of the good qubit. (b)~Windowed phase estimation. The window state $W$ replaces the Hadamard layer, and $G_i$ is the Grover iterate built from $\mathcal A$. After the inverse QFT, the phase is decoded into a separate register $\hat c$.}
\label{fig:circ-estimation}
\end{figure}

This stage uses a tree-structured state-preparation circuit, distinct from Algorithm~2's table lookup. Conditional prefix rotations prepare the observation state; address-conditioned rotations at the leaves encode values from the matrix. The implementation compiles these rotations from the data rather than querying stored KP-tree norm summaries. Fig.~\ref{fig:circ-estimation}(a) shows this circuit for $n=4$ observations.

Doriguello \textit{et al.} obtain confidence by retaining several phase registers and taking a coherent median. The implementation includes that construction and a windowed quantum phase estimation (QPE) circuit, which instead prepares a single shaped phase register, following established tapering methods~\cite{Patel2026}. In either case, an estimate is accurate only on the good-estimation event; failed branches remain reversible but carry no accuracy guarantee.

\subsection{Approximate joining-value processing}\label{sec:approx-processing}

The second stage estimates the joining value $J_i$ of~\eqref{eq:sign-consistent-join} and converts it into a search key. The ratio is defined, and orders the features correctly, only if its denominator $1-\operatorname{sgn}(a_i)b_i$ is positive. We now show that the assumptions of Algorithm~3 guarantee this.

Algorithm~3 uses the current normalised active correlations as its direction, instead of the sign vector $\eta$ in~\eqref{eq:path-direction}. With $\widetilde\beta$ the current coefficient vector,
\begin{equation}
\eta_A=\lambda_t^{-1}X_A^{\mathsf T}\bigl(y-X\widetilde\beta(\lambda_t)\bigr),\qquad
1-\epsilon\le\zeta_j\eta_j\le1\quad(j\in A),
\end{equation}
where $\zeta_j$ is the sign of $\widetilde\beta_j$, kept at its previous value when the coefficient is zero at an event. The inequalities are the active part of the approximate-KKT assumption and give $\|\eta_A\|_\infty\le1$. With $X_A$ of full column rank, the path vectors are $r=y-X_AX_A^+y$ and $s=X_A(X_A^{\mathsf T}X_A)^{-1}\eta_A$, and the incoherence condition bounds the slope correlation of every inactive feature:
\begin{equation}
|b_i|=\bigl|(X_A^+X_i)^{\mathsf T}\eta_A\bigr|
\le\|X_A^+X_{A^c}\|_1\|\eta_A\|_\infty\le\alpha_A<1,
\end{equation}
where $\|\cdot\|_1$ is the maximum absolute column sum. The denominator is therefore at least $1-\alpha_A>0$. This holds for exact correlations; estimates on failed branches carry no such guarantee.

In the circuit, the estimated slope correlation is first clipped to $[-c,c]$ with $c=\lfloor\alpha_AS\rfloor/S$. The circuit then forms the denominator and divides in fixed point, keeping the remainder so the division can be reversed. The quotient becomes an integer key in reversed order, so a larger joining estimate gets a smaller key, as minimum finding requires. Padded addresses receive the largest key and are never returned. Fig.~\ref{fig:circ-estimation}(b) shows the windowed estimator.

\subsection{Approximate selection and classical return}\label{sec:approx-return}
Approximate minimum finding searches the integer keys with per-event failure budget $\delta_{\rm path}/T_{\rm path}$. Proposition~\ref{prop:search-budget} determines the search budget and the allowed probability of a bad estimate. Proposition~\ref{prop:joining-key-error} gives the accuracy required of the keys to select a near-best feature.

The measurement returns a feature address and its key. The classical controller then recomputes that feature's joining value from its data column and the current path vectors. Writing $c_\epsilon=1-\epsilon/(1+\alpha_A)$, it sets
\begin{equation}\label{eq:approximate-next-knot}
 \lambda_{t+1}=\min\!\left\{\lambda_t,\,
 \max\!\left\{\lambda_{\rm cross},J_j/c_\epsilon\right\}\right\},
\end{equation}
where $\lambda_{\rm cross}$ is the largest valid crossing value, or $-\infty$ if absent. A zero joining bound is handled classically. The controller uses the recomputed value $J_j$, rather than the measured key. Capping can produce a zero-length step. The one-event selection guarantee is conditional on the supplied bounds; a full path guarantee also requires the source algorithm's uniform path assumptions.

\subsection{Circuit resources and alternative lookup models}\label{sec:resource-model}
We separate three resource descriptions: accumulator widths, comparator workspace, and lookup-cost models. Here $w$ is the signed data-word width, $m_U,m_D$ are circuit accumulator widths, and padded table sizes are $d_+=2^{\max(1,\lceil\log_2|I|\rceil)}$ and $n_+=2^{\max(1,\lceil\log_2n\rceil)}$. For signed $w$-bit inputs, a product has magnitude at most $2^{2w-2}$. Thus a generic sufficient signed width for a sum of $n$ products is $2w+\lceil\log_2 n\rceil$. The numerator accumulator has an additional factor $2^g$, so generic sufficient accumulator widths are
\begin{equation}
m_A=2w+g+\lceil\log_2 n\rceil,\qquad
m_B=2w+\lceil\log_2 n\rceil.
\end{equation}
Only the numerator width includes the extra $g$ bits because $A_i$ is multiplied by $2^g$, while $B_i$ is not. In each generated circuit, we choose accumulator widths $m_U\le m_A$ and $m_D\le m_B$ from the encoded data, and then allocate additional clean workspace for the comparisons. Exact-rational comparisons need enough workspace for products with the supplied rational bounds.

The counts are logical resources for the stated circuits. A doubly controlled $X$ (CCX) counts as one Toffoli. A $k$-controlled X, for $k\ge3$, is charged $2k-3$ Toffolis using clean decomposition ancillas, which are not counted in the circuit width. The $T$-gate counts in the lookup lower bound are a separate Clifford+$T$ measure and are not identified with these assigned Toffoli counts.

Finally, unary iteration and QROAM provide alternative analytical lookup costs. For a table of $D\ge2$ words, each $w$ bits wide, and a permitted power-of-two block size $K$ satisfying $1\leq K\leq D$, the QROAM model has analytical form
\begin{equation}
C_{\mathrm{QROAM}}=2\left(\left\lceil\frac{D}{K}\right\rceil-1\right)+(K-1)w
\end{equation}
where each Fredkin is counted as one Toffoli. The schedule requires $(K-1)w$ additional initially clean qubits. The block schedule retains the other loaded words until its adjoint is applied; the oracle accounting charges loading and its inverse separately, without measurement-based uncomputation. This data-loading isometry is not itself the stateless XOR lookup required by Theorem~\ref{row-lookup-lower}: a clean query would additionally copy the selected word and restore the loaded block. These costs apply specifically to the stated QROAM schedule~\cite{Babbush2018,Berry2019,Low2024}.

\section{Theoretical Analysis}\label{sec:theory}

This section gives the guarantees that govern the implemented selectors. We first separate errors in representing the admission interval from errors in the encoded data. We then derive a sufficient precision for a single joining decision, relate that precision to the cost of the emitted arithmetic, and state the lookup bounds with the models on which they depend. The final subsection gives the finite-register and accumulated-error bounds used by the approximate selector. The assumptions and proofs are kept separate from the experimental procedures and numerical evidence in Sections~\ref{sec:methods} and~\ref{sec:results}.

\subsection{Admission bounds and encoded joining values}\label{sec:admission}

The comparator in Section~\ref{sec:comparator} is exact for the integers it receives. That statement does not make a rounded admission interval equivalent to the real interval $(0,\lambda_t)$. Let $L$ be the integer upper bound used by the circuit, so the circuit admits encoded values below $L/2^g$.

\begin{proposition}[Effect of the upper-bound representation]\label{prop:upper-bound-representation}
Assume the encoded joining values equal the corresponding real values. When $L/2^g<\lambda_t$, every candidate in $[L/2^g,\lambda_t)$ is incorrectly excluded.  If $L=\lceil 2^g\lambda_t\rceil$, then no candidate below $\lambda_t$ is excluded, but candidates in
\[
  [\lambda_t,\,\lceil 2^g\lambda_t\rceil/2^g)
\]
may be admitted. This interval has width less than $2^{-g}$.
\end{proposition}

\begin{proof}
A candidate passes the upper-bound test exactly when $\lambda<L/2^g$. If the represented bound lies below $\lambda_t$, all values between that bound and $\lambda_t$ fail the test. With outward rounding, $L/2^g\ge\lambda_t$, so every $\lambda<\lambda_t$ passes the upper-bound test, while values at or above $\lambda_t$ can pass only below the rounded bound. The width follows from $0\le\lceil x\rceil-x<1$.
\end{proof}

Nearest rounding gives the first case when the fractional part of $2^g\lambda_t$ lies in $(0,1/2)$ or a half-integer tie rounds down.

Exact-rational admission removes the representation error relative to the stored rational knot. It does not remove the difference between that stored knot and a full-precision path knot, nor does it remove error in the encoded data. The arithmetic comparator, admission-bound representation, and data quantisation are therefore separate parts of the correctness argument.

For the data-encoding analysis, we fix one path segment and treat $r$ and $s$ as exact classical vectors.

Let
\begin{equation}
\begin{aligned}
 a_i&=X_i^{\mathsf T}r,\qquad b_i=X_i^{\mathsf T}s,\\
 \lambda_{i,\sigma}&=\frac{a_i}{\sigma-b_i},\quad \sigma\in\{-1,+1\}.
\end{aligned}
\end{equation}
Each entry of $X$, $r$, and $s$ is rounded to the nearest multiple of $2^{-f}$. The resulting correlations are $\widetilde a_i=a_i+\Delta a_i$ and $\widetilde b_i=b_i+\Delta b_i$, where $\Delta a_i$ and $\Delta b_i$ are the errors introduced by rounding.

For each feature $i$, define
    \begin{align}
 E_i^a&=2^{-f-1}\bigl(\|r\|_1+\|X_i\|_1\bigr)+n4^{-f-1},\\
 E_i^b&=2^{-f-1}\bigl(\|s\|_1+\|X_i\|_1\bigr)+n4^{-f-1}.
\end{align}

\begin{proposition}[One-event encoding error]\label{prop:encoding-error}
The correlation errors are bounded by $|\Delta a_i|\le E_i^a$ and $|\Delta b_i|\le E_i^b$. If a branch satisfies $|\sigma-b_i|>E_i^b$, then its encoded joining value satisfies
\begin{align}
 \widetilde\lambda_{i,\sigma}-\lambda_{i,\sigma}
 &=\frac{\Delta a_i+\lambda_{i,\sigma}\Delta b_i}
         {\sigma-b_i-\Delta b_i},\\
 |\widetilde\lambda_{i,\sigma}-\lambda_{i,\sigma}|
 &\le E_{i,\sigma}:=
 \frac{E_i^a+|\lambda_{i,\sigma}|E_i^b}
      {|\sigma-b_i|-E_i^b}.
\label{eq-event-encoding}
\end{align}
\end{proposition}

\begin{proof}
Write each rounded input as $x+e_x$, where $|e_x|\le2^{-f-1}$. For a product, $|(x+e_x)(y+e_y)-xy|\le |x||e_y|+|y||e_x|+|e_xe_y|$. Summing this inequality over the observations gives the stated bounds for both inner products. Substituting $a_i+\Delta a_i$ and $b_i+\Delta b_i$ into the ratio and subtracting $a_i/(\sigma-b_i)$ gives the identity. The condition $|\sigma-b_i|>E_i^b$ fixes the sign of the denominator and bounds its magnitude below by $|\sigma-b_i|-E_i^b$. Applying the correlation-error bounds gives the stated ratio bound.
\end{proof}

\begin{corollary}[Winner preservation on the grid]\label{cor:winner}
 Suppose the denominator condition of Proposition~\ref{prop:encoding-error} holds for every candidate branch, and the exact winner $\lambda^*$ is unique. For grid bounds $T/2^g$ and $L/2^g$, the encoded selector preserves the exact winning candidate if
\begin{enumerate}
 \item[(i)] the winner obeys $T/2^g<\lambda^*-E^*$ and $\lambda^*+E^*<L/2^g$;
 \item[(ii)] every other candidate obeys at least one of
    \[
     \lambda+E<\lambda^*-E^*,\quad
     \lambda-E\ge L/2^g,\quad
     \lambda+E\le T/2^g,
    \]
    where $E^*$ and $E$ are the respective bounds $E_{i,\sigma}$.
\end{enumerate}
\end{corollary}

\begin{proof}
By Proposition~\ref{prop:encoding-error}, $\lambda-E\le\tilde\lambda\le\lambda+E$ for
every candidate. Condition~(i) then places $\tilde\lambda^\ast$ strictly inside
the admission window. Each alternative in~(ii) gives
$\tilde\lambda<\tilde\lambda^\ast$, $\tilde\lambda\ge L/2^g$, or
$\tilde\lambda\le T/2^g$, and the strict admission test rejects the last two. Hence the encoded maximiser is the exact winner.
\end{proof}

The proposition applies to a single event and assumes $X$, $r$, and $s$ are the fixed inputs to that decision. A small denominator amplifies correlation error, while a small winner margin makes a changed ordering possible.
\subsection{Sufficient and worst-case necessary precision}\label{sec:precision}

The preceding error bound gives a data-dependent sufficient precision. Define the minimum denominator separation over both sign branches,
\[
 \mu=\min_{i,\sigma}|\sigma-b_i|.
\]
Assume $\mu>0$, a unique admissible winner $\lambda^*\in(0,\lambda_t)$, and no candidate equal to $\lambda_t$. Let $\lambda_2$ be the largest other admissible candidate and define the decision margin
\begin{equation}
\begin{aligned}
 \Delta=\min\biggl\{&\lambda^*-\lambda_2,\ \lambda_t-\lambda^*,\ \lambda^*,\\
 &\min_{\lambda_{i,\sigma}>\lambda_t}(\lambda_{i,\sigma}-\lambda_t)\biggr\}>0,
\end{aligned}
\end{equation}
where an empty minimum, including the runner-up gap when there is no other admissible candidate, is $+\infty$. Also set
\begin{align}
 \rho_i^a&=\frac{\|r\|_1+\|X_i\|_1}{2}+\frac n4,\qquad
 \rho_i^b=\frac{\|s\|_1+\|X_i\|_1}{2}+\frac n4,\\
 \Gamma&=\max_{i,\sigma}\bigl(\rho_i^a+|\lambda_{i,\sigma}|\rho_i^b\bigr).
\end{align}

\begin{theorem}[Sufficient precision for one joining decision]\label{thm:sufficient-precision}
Under the assumptions above, let
\begin{equation}\label{eq:sufficient-f}
 f^*=\max\left\{1,\
 \left\lfloor\log_2\frac{4\Gamma}{\mu\Delta}\right\rfloor+1,\
 \left\lceil\log_2\frac{2\max_i\rho_i^b}{\mu}\right\rceil\right\}.
\end{equation}
For every integer $f\ge f^*$, nearest-grid encoding preserves the winning candidate under exact admission against $\lambda_t$, provided the signed words do not overflow.
\end{theorem}
\begin{proof}
Proposition~\ref{prop:encoding-error} gives $E_i^a\le2^{-f}\rho_i^a$ and $E_i^b\le2^{-f}\rho_i^b$. The last term in~\eqref{eq:sufficient-f} ensures $E_i^b\le\mu/2$, so each encoded denominator has the same sign as the exact denominator and magnitude at least $\mu/2$. The middle term then yields $E_{i,\sigma}\le2^{1-f}\Gamma/\mu<\Delta/2$. The winner remains positive and below $\lambda_t$. Every other admissible candidate remains below it, candidates above $\lambda_t$ remain above the knot, and nonpositive candidates cannot move past the winner. The uniqueness, margin, and no-boundary-equality assumptions exclude ties and boundary cases.
\end{proof}

Theorem~\ref{thm:sufficient-precision} guarantees that the same candidate
maximises the exact and encoded joining values under the stated admission
conditions. The D\"urr--H\o{}yer search budget separately controls the
probability of missing the encoded maximiser. The next proposition shows
why a worst-case guarantee for algorithms that see only the quantised
data must account for the selection margin.

\begin{proposition}[Worst-case necessity of margin-dependent precision]\label{prop:necessary-precision}
Let $n\ge2$ be even and $f\ge\lceil\log_2 n\rceil+1$. Any rule that reads the
data only through their nearest-rounded $f$-bit encodings and outputs the
exact winning candidate with probability greater than $1/2$ on every instance
with $\Gamma/(\mu\Delta)\le K$ must have
\[
  f>\log_2 K-3.
\]
\end{proposition}

\begin{proof}
We construct two one-active-feature LARS states with $\mu=1$, a unique
winner, and identical nearest-rounded encodings with $f$ fractional bits of $X$, $r$, and $s$,
but different winning candidates, and show that
$\Gamma/(\mu\Delta)\le 2^{f+3}$.

Let $p=\lceil\log_2 n\rceil$, $c=2^{-p}$, and $\delta_f=2^{-f-2}$. Use the
active column $\mathbf 1_n$ with positive sign, residual $r_k=(-1)^k$,
direction $s=\mathbf 1_n/n$, and response $y=r+(2/n)\mathbf 1_n$. Construct
two inactive columns in each instance, with entries $(-1)^k x_i$, where
$x_i\in\{c,\,c+\delta_f\}$; swap which feature receives the larger value to
form the second instance. Because $p\le f$, $c$ is a multiple of $2^{-f}$, and
$c+\delta_f$ lies a quarter step above it, so it rounds to $c$; every other
entry is identical in the two instances. Hence both instances have the same
nearest-rounded encodings. The active feature has knot $2$, each inactive
feature has $b_i=0$, and their positive-branch joining values are
$a_i=nx_i$. Thus the unique winners differ, while the observed encoded inputs
are identical.

Set $q=n(c+\delta_f)$. Since $nc\ge1/2$ and $n\delta_f\le1/8$, we have
$1/2\le q\le9/8$, $\mu=1$, and the winner--runner-up gap is
$\Delta=n\delta_f$. The winner is at least $1/2$ and lies at least $7/8$ below
the knot; since $\Delta\le1/8$, neither boundary determines the margin. For
any candidate with $x_i\le c+\delta_f$, the definitions of $\rho_i^a$ and
$\rho_i^b$ give
\[
\begin{aligned}
 \rho_i^a&=\frac{3n}{4}+\frac{nx_i}{2}, &
 \rho_i^b&=\frac12+\frac{nx_i}{2}+\frac n4,\\
 |\lambda_{i,\sigma}|&\le nx_i\le q.
\end{aligned}
\]
Consequently
\[
 \Gamma\le\frac{3n}{4}+\frac q2+
 q\left(\frac12+\frac q2+\frac n4\right)
 \le\frac{33n}{32}+\frac{225}{128}\le2n
 \quad(n\ge2).
\]
It follows that
\[
 \frac{\Gamma}{\mu\Delta}
 \le\frac{2n}{n\,2^{-f-2}}
 =2^{f+3}.
\]

A rule receiving identical encoded data has the same output distribution on
both states. Because their winners differ, its success probabilities sum to
at most one, so it fails with probability at least $1/2$ on one of them. If
$f\le\log_2 K-3$, then $2^{f+3}\le K$, so both states lie in the class,
contradicting the hypothesis. Hence $f>\log_2 K-3$.
\end{proof}

When the two leading candidates are close, even a small rounding error can change which one wins. The sufficient precision bound accounts for this gap, and the worst-case construction shows that rounding can hide the difference between the winners of two instances.

On the class $\Gamma/(\mu\Delta)\le K$, the margin term of
Theorem~\ref{thm:sufficient-precision} is at most $\lfloor\log_2 K\rfloor+3$, whereas the
smallest integer satisfying the necessary condition is
$\lfloor\log_2 K\rfloor-2$; the two thresholds differ by five bits. This is a
worst-case indistinguishability result for the class, not a necessary
precision for each input. It is restricted to the stated encoding-only
decision model and precision regime, and is not a lower bound for selectors
with additional precision, side information, or a different data
representation. Because the construction has $\mu=1$, it isolates the margin
term; the denominator-separation term in~\eqref{eq:sufficient-f} is not shown
to be necessary and can still require greater precision.
\subsection{Circuit cost induced by precision}

Theorem~\ref{thm:sufficient-precision} bounds the precision needed to preserve an event; the circuit cost also depends on how the arithmetic is compiled. We state the cost for the default Algorithm~2 oracle with ancilla-free adders described in Section~\ref{sec:resource-model}. These counts are exact or upper bounds for that emitted circuit family, not lower bounds on every reversible implementation. We use the resource convention of Section~\ref{sec:resource-model}: a CCX is one Toffoli, and a $k$-controlled $X$ for $k\ge3$ is assigned $2k-3$ Toffolis using clean decomposition workspace.

For an $m$-bit accumulator, a controlled addition of a classical constant has a cost determined by the bit pattern of that constant. If a set bit at position $p$ causes a suffix of $L=m-p$ targets, the emitted gates have $c,c+1,\ldots,c+L-1$ controls, where $c$ is the number of external controls. Define
\begin{equation}
 \begin{aligned}
 Q_2(L)&=L^2,\\
 Q_1(L)&=(L-1)^2,\\
 Q_0(L)&=\max(L-2,0)^2.
 \end{aligned}
\end{equation}

\begin{samepage}
\begin{lemma}[Controlled constant-adder count]\label{lem:adder-cost}
For $c\in\{0,1,2\}$, adding the constant $v$ to an $m$-bit register costs
\[
 \sum_{p:\,(v\bmod2^m)_p=1}Q_c(m-p)
\]
Toffolis under the convention above.
\end{lemma}
\end{samepage}
\begin{proof}
For each set bit $p$ of the two's-complement constant, the adder emits targets $p$ through $m-1$. The corresponding gates have $c,c+1,\ldots,c+m-p-1$ controls. Zero- and one-controlled $X$ gates cost no Toffolis, a CCX costs one, and a gate with $k\ge3$ controls is charged $2k-3$. Summing over the suffix gives $Q_c(m-p)$; summing over all set bits proves the formula.
\end{proof}

Lemma~\ref{lem:adder-cost} prices the controlled constant additions from which
the oracle's arithmetic is built. Theorem~\ref{thm:precision-cost} applies it to the signed
multiply--accumulates, including their uncomputation.

\begin{theorem}[Cost of the emitted multiply--accumulates]\label{thm:precision-cost}
For the default ancilla-free oracle, the compute and uncompute
multiply--accumulates cost exactly
\begin{equation}\label{eq:mac-cost}
 C_{\rm MAC}=2n\left[\mathcal M(m_U-g,w)+\mathcal M(m_D,w)\right],
\end{equation}
where $(\cdot)_+=\max(\cdot,0)$,
\begin{align*}
 \mathcal M(m,w)={}&\sum_{i,j=0}^{w-2}(m-i-j)_+^2+(m-2w+2)_+^2\\
 &+2\sum_{j=0}^{w-2}S(m-w+1-j),\\
 S(L)={}&\begin{cases}L(L+1)(2L+1)/6,&L>0,\\0,&L\le0.\end{cases}
\end{align*}
\end{theorem}

\begin{proof}
In a signed $w$-bit product, each pair of non-sign bits adds a positive power
of two under two controls; by Lemma~\ref{lem:adder-cost} these contribute the
squared suffix lengths in $\mathcal M$, and the product of the two sign bits
contributes the term $(m-2w+2)_+^2$. Pairs with exactly one sign bit add
negative two's-complement constants, which are contiguous runs of set bits;
their squared suffix costs sum to $S$. When a constant's lowest set bit lies
at or beyond the register width it vanishes modulo $2^m$, which the
truncations $(\cdot)_+$ and $S(L)=0$ for $L\le0$ record. There are $2n$ products in compute and
the same number in uncompute, giving~\eqref{eq:mac-cost}. The factor $2^g$ in $A_i$ shifts every addition into the numerator by $g$
positions, so that register acts as an $(m_U-g)$-bit accumulator.
\end{proof}

The count~\eqref{eq:mac-cost} is exact for any register widths. Its growth
with precision follows once the widths are expressed in terms of $f$: data
words carry $f+O(1)$ bits, and products of two such words need about twice
as many.

\begin{corollary}[Precision scaling of the arithmetic]\label{cor:mac-scaling}
Fix $n$, $g$, and nondegenerate input ranges. If the emitted register
widths satisfy $w=f+O(1)$, $m_D=2f+O(1)$, and $m_U-g=2f+O(1)$, then
$C_{\rm MAC}=\Theta(nf^4)$.
\end{corollary}

\begin{proof}
The double sum in $\mathcal M$ has $O(w^2)$ terms of size $O(m^2)$, and the
$S$-sum has $O(w)$ terms of size $O(m^3)$, where $m=\Theta(f)$; both are
$O(f^4)$, so $C_{\rm MAC}=O(nf^4)$. For the lower bound, the sign-bit terms
contribute $\Theta(f)$ values $S(L)$ with $L=\Theta(f)$, and
$S(L)=\Theta(L^3)$, so $C_{\rm MAC}=\Omega(nf^4)$.
\end{proof}

The multiply--accumulates are not the only arithmetic in the oracle. The
comparator forms the cross-products of Lemma~\ref{lem:comparator} from the
accumulated values, and the lookups that feed the multiply--accumulates have
a cost of their own. For exact-rational bounds $p_\ell/q_\ell$ and $p_u/q_u$
in the native units of $A/D$, with positive denominators and at most $b$ bits
per constant, the cross-products are held in a work register of width
\begin{align}
 H&=\max_{h\in\{\ell,u\}}\bigl(q_h2^{m_U-1}+|p_h|2^{m_D-1}+1\bigr),
 \label{eq:rational-H}\\
 m_W&=1+\operatorname{bitlen}(H),\label{eq:rational-mW}
\end{align}
where $\operatorname{bitlen}$ is the unsigned binary length. The next
proposition bounds these components; unlike the multiply--accumulate count,
they are upper bounds rather than exact counts.

\begin{proposition}[Comparator and lookup costs]\label{prop:component-cost}
For the default ancilla-free oracle:
\begin{enumerate}
 \item[(i)] the grid comparator and its inverse cost \[O(m_D^3+(m_D+1)m_U^3).\]
  \item[(ii)] the width $m_W$ in~\eqref{eq:rational-mW} prevents overflow, and
 the rational comparator and its inverse cost
 \[O(m_D^3+(m_U+m_D+1)m_W^3)\] which is $O(f(f+b)^3)$ at fixed $g$ and bounded
 input ranges.
 \item[(iii)] matrix and vector lookups cost \[O(n(d_++n_+)w)\] where $d_+$ and
 $n_+$ are the padded feature and row-table sizes.
\end{enumerate}
\end{proposition}

\begin{proof}
(i) By Lemma~\ref{lem:adder-cost}, each constant addition on an $m$-bit
register costs $O(m^3)$. The grid comparator performs $O(m_D+1)$ additions
into the numerator register and constant shifts on the denominator.

(ii) Since $|A|\le2^{m_U-1}$ and $|D|\le2^{m_D-1}$, each cross-product
$qA-pD$ has magnitude at most $q2^{m_U-1}+|p|2^{m_D-1}$. The added $1$ covers
the strict-comparison offset, and one further bit holds the sign, so no
reachable value overflows a register of width $m_W$. When the constants have
at most $b$ bits, $m_W=O(\max(m_U,m_D)+b)$, and counting the comparator's
controlled additions by Lemma~\ref{lem:adder-cost} gives the stated bound.

(iii) The explicit row-loop oracle applies $O(n)$ matrix and vector lookups,
each with cost linear in the padded table size and the word width.
\end{proof}

Combining these costs with the sufficient precision of
Theorem~\ref{thm:sufficient-precision} gives the cost of running either oracle at the sufficient data precision.

\begin{corollary}[Oracle cost at sufficient precision]\label{cor:oracle-cost}
Under the hypotheses of Corollary~\ref{cor:mac-scaling}, at $f=f^*$ the
emitted grid-oracle cost is
\begin{equation}\label{eq:precision-oracle-cost}
 O\!\left(n(d_++n_+)f^*+n(f^*)^4\right),
\end{equation}
and the exact-rational version is
\begin{equation}\label{eq:rational-oracle-cost}
 O\!\left(n(d_++n_+)f^*+n(f^*)^4+f^*(f^*+b)^3\right).
\end{equation}
\end{corollary}

\begin{proof}
Add Corollary~\ref{cor:mac-scaling} and
Proposition~\ref{prop:component-cost}, using $w=f+O(1)$ and
$m_U,m_D,m_W=O(f+b)$, and substitute $f=f^*$.
\end{proof}

The grid cost in Corollary~\ref{cor:oracle-cost} is evaluated at the sufficient data precision. The grid oracle also needs its represented admission bounds to satisfy the margin conditions from the admission analysis to preserve the winner. The rational oracle inherits the guarantee of Theorem~\ref{thm:sufficient-precision} when supplied the exact knot and a lower bound of zero for initial admission. With a stored approximation, it compares exactly against that stored knot. For carried knots with $b=O(f^*)$, the last term
of~\eqref{eq:rational-oracle-cost} is absorbed by the arithmetic term. These
are costs of one oracle call. A complete selection under the prescribed
adaptive search budget multiplies them by
$O(\sqrt{d_+}\log(T_{\rm path}/\delta_{\rm path}))$ for a horizon of $T_{\rm path}$ events
and total failure budget $\delta_{\rm path}$, with bounds uniform over reachable
incumbents.

The width hypotheses are essential: they hold for fixed row count, fixed
admission precision, and fixed input ranges as data precision increases. They
are not uniform statements when $n$ or the data ranges grow with $f$. These
results concern the default adder construction; the compiled efficient
arithmetic described in Section~\ref{sec:results} has different gate counts.

\subsection{Lookup and model-dependent lower bounds}

The circuit cost above includes the explicit lookup architecture. Its scaling can be stated separately from lower bounds that apply to a larger class of circuits. Let $D$ denote the number of candidate features in a joining search, and assume first that $D$ is a power of two.

Throughout this subsection we fix $n$, $(f,g)$, the per-event failure
probability, and the data and arithmetic widths, so that only the address
widths grow with $D$. We assume the builder emits the recursive tree lookup
without table compression, cancellation, or backend optimisation. For a row
table $T^{(k)}$ of $D$ words of width $w$, let
\[
  W_k=\sum_{j=0}^{D-1}\operatorname{popcount}\bigl(T^{(k)}_j\bigr)
\]
be its total number of set bits. Since $D$ is a power of two, the tables are
unpadded, and the adaptive search is run until its prescribed budget is
exhausted.

\begin{theorem}[Cost of the emitted tree-routing lookup]\label{thm:tree-routing-cost}
Under these assumptions, and for $D\ge4$:
\begin{enumerate}
  \item[(i)] the emitted lookup of row $k$ contains exactly $W_k$ leaf-write
  Toffolis;
  \item[(ii)] on table families with $W_k=\Theta(Dw)$ in every row, the
  matrix-lookup part costs $\Theta(nDw)$ Toffolis per oracle, and at fixed $n$
  and $w$ the full oracle's gate count and emitted depth are $\Theta(D)$;
  \item[(iii)] one selection costs $\Theta(D^{3/2})$ at fixed $n$ and precision, with
  matrix-lookup contribution
  \[\Theta\bigl(nD^{3/2}w\log(T_{\rm path}/\delta_{\rm path})\bigr).\]
\end{enumerate}
\end{theorem}

\begin{proof}
(i) The builder visits each leaf and emits one controlled X for every set bit
in its table word. For $D\ge4$, each leaf write has two controls and is a
Toffoli, so the number of leaf-write Toffolis is exactly $W_k$, in addition to
$O(D)$ routing gates.

(ii) The table-family hypothesis gives $\Theta(Dw)$ writes per row and hence
$\Theta(nDw)$ matrix-lookup cost per oracle. All leaf writes use the lowest
address bit as a control and therefore cannot share a depth layer; the
traversal gives a matching serial upper bound. There are $4n$ matrix-lookup
applications in the full oracle, and under the fixed-width hypotheses its
other terms do not grow with $D$.

(iii) Each repetition uses $\Theta(\sqrt D)$ search units, and the prescribed
repetition count is $\Theta(\log(T_{\rm path}/\delta_{\rm path}))$. Multiplying by the
per-oracle cost gives the selection bounds.
\end{proof}

This is a worst-case statement about the uncompressed builder; tables with
repeated words can be cheaper in another circuit construction. The unpadded,
budget-exhausting assumptions are needed for the lower bound in~(iii): with
padding, a sampled invalid address can skip a value read.

\begin{corollary}[Necessary lookup scaling in the row-loop architecture]\label{cor:lookup-scaling}

Under the assumptions of Theorem~\ref{thm:tree-routing-cost}, suppose lookup cost per search
unit is $\Theta(nC(D,w))$ and arithmetic cost is $C_a$, with matching bounds
uniform over incumbents. At fixed confidence, a selection cost with a smaller
feature-count exponent than a classical $\Theta(nD)$ scan requires
$C(D,w)=o(\sqrt D)$, since the prescribed selection costs
\[
  \Theta\!\left(\sqrt{D}\log(T_{\rm path}/\delta_{\rm path})\,[nC(D,w)+C_a]\right).
\]
\end{corollary}

\begin{proof}
The selection uses $\Theta(\sqrt D\log(T_{\rm path}/\delta_{\rm path}))$ search units,
each costing $\Theta(nC(D,w)+C_a)$, which gives the displayed cost. If $C(D,w)$ is not $o(\sqrt D)$, then $C(D,w)\ge c\sqrt D$ for some $c>0$ and
infinitely many $D$, and along those $D$ the lookup term alone gives
$\Omega(nD)$.
\end{proof}

This condition is necessary but not sufficient, because arithmetic and other
costs must also be small enough.

Theorem~\ref{thm:tree-routing-cost} counts gates for the tree circuit we
build. The next theorem asks what happens if we replace that circuit with a
different one. It gives a lower bound even when the algorithm can choose
how to build each lookup and which rows to query, provided it follows the
\emph{measurement-free row-lookup model}. In this model, an algorithm
accesses the encoded matrix only through exact row lookups
\[
  O_k|j,z\rangle=|j,\,z\oplus\tilde x_{kj}\rangle,
\]
each implemented by a measurement-free circuit on at most $q$ qubits. Each
lookup implements this map for every address and every output-register state,
returns clean auxiliary qubits to $|0\rangle$ and restores dirty ones for
every input state, acts as the identity on all other algorithm registers, and
conveys no table information through any other output. The algorithm's
initial state and its operations outside these lookups are independent of the
table except through query and measurement outcomes, and the full circuit cost
of every lookup is charged. For total-gate
counts we fix a finite bounded-fan-in gate set and assume $q$ is polynomially
bounded in $n$, $d$, and $w$. The model covers any such circuit, but it does
not cover arbitrary QRAM devices, measurement-assisted access, or data
generated by an efficient circuit.

We call such an algorithm a \emph{selector} if, at one kink, it outputs a
maximiser of the encoded joining values with probability at least $2/3$.
Costs are worst case over the instance family, and in expectation for
randomised algorithms.

\begin{theorem}[Exact selection with measurement-free row lookups]
\label{row-lookup-lower}
Let $n\ge2$ be even and $d\ge4$ with $d>\log_2 n$, let $w\ge f+2$, and let
$w'=w-\lceil\log_2 n\rceil-4\ge3$ be the number of free low-order bits per
entry. On a suitable family of valid LARS states with $d$ inactive candidates, every
selector needs
\begin{enumerate}
  \item[(i)] $\Omega(n\sqrt d)$ row lookups,
  \item[(ii)] $\tilde\Omega(dw')$ gates per lookup, and hence
  \item[(iii)] $\tilde\Omega(nd^{3/2}w')$ gates per selection.
\end{enumerate}
If $q^2\le c\,dw'$ for a sufficiently small constant $c$, then a selection over
Clifford$+T$ also needs $\Omega(nd\sqrt{w'})$ $T$ gates.
\end{theorem}

\begin{proof}
Appendix~\ref{app:row-lookup-proof} constructs LARS states that encode a
maximum-Hamming-weight problem. It proves the query and per-lookup gate
bounds on the same input family, so the stateless lookup model allows
the two bounds to be multiplied.
\end{proof}

When $q$ is too large for the condition $q^2\le c\,dw'$, the $T$-count
conclusion may be vacuous.

\subsection{Error budget for the approximate selector}\label{sec:window}

Algorithm~3 uses estimated correlations to choose the next feature. The
window bound tells us how often a correlation estimate can miss its
tolerance. The search bound shows how those misses affect a search that
uses the estimator many times. The joining-key bound then shows how far
estimates within tolerance can move a joining value. Together, these bounds
tell us how close the selected feature's joining value is to the best one
and how often the search can miss that target.

The windowed implementation uses a shaped phase-register state in place
of repeated phase registers and a coherent median. The following lemma
bounds its error probability for a finite register. The planner uses the
slightly larger bound $5\cdot4^{-k}$.

For integers $L\ge2$ and $k\ge1$, let $b$ be uniform on $\{0,\dots,L-1\}$ and
let $c=b^{*k}$ be its $k$-fold convolution, supported on $T=k(L-1)+1$ values.
The \emph{order-$k$ window} is the phase-register state proportional to
$\sum_t c_t|t\rangle$.

\begin{lemma}[Tail bound for a convolution window]\label{lem:window-tail}
Phase estimation with the order-$k$ window in a register of dimension $M\ge T$
estimates every eigenphase $\phi$ to within circular distance $1/L$, except
with probability at most $4\cdot4^{-k}$. That is, its outcome $y$ satisfies
\[
  \Pr\bigl(|y/M-\phi|_{\rm circ}\ge 1/L\bigr)\le 4\cdot4^{-k}.
\]
\end{lemma}

\begin{proof}
The phase outcome probability is
\[
 P_\phi(y)=\frac{1}{MZ}\Bigl|\sum_t c_te^{2\pi it(\phi-y/M)}\Bigr|^2,\qquad Z=\sum_t c_t^2.
\] The Fourier transform of the uniform window obeys $|\widehat b(x)|=|\sin(\pi Lx)/(L\sin\pi x)|\le(2Lx)^{-1}$ for $x\in(0,1/2]$, since $\sin\pi x\ge2x$ there. Hence the $k$-fold convolution has Fourier magnitude at most $(2Lx)^{-k}$. Since $Z\ge1/T$ by Cauchy--Schwarz, the probability at a point at circular distance $x$ is at most $(T/M)(2Lx)^{-2k}$. Put $a=M/L\ge1$. On either side of $\phi$, the tail outcomes are separated by $1/M$. Their scaled distances are at least $1+j/a$, for $j=0,1,\ldots$. For $j\ge1$, put $u=1+(j-1)/a$ and $v=1+j/a$. Bernoulli's inequality
$(v/u)^{2k-1}\ge1+(2k-1)(v/u-1)$ gives
\[
 v^{-2k}\le\frac{a}{2k-1}\bigl(u^{-(2k-1)}-v^{-(2k-1)}\bigr),
\]
and these bounds telescope, so
\[
 \sum_{j\ge0}(1+j/a)^{-2k}\le1+\frac{a}{2k-1}.
\]
It gives a one-sided contribution at most
\[
 4^{-k}\left(\frac{T}{M}+\frac{T}{L(2k-1)}\right).
\]
The two sides therefore contribute at most
\[
 2\cdot4^{-k}\left(\frac{T}{M}+\frac{T}{L(2k-1)}\right)
 \le 4\cdot4^{-k},
\]
since $T/M\le1$ and $T/L\le2k-1$. This proves the stated constant. The estimate is uniform in $\phi$, so it also applies when the input is a superposition of eigenstates.
\end{proof}
The composed search has two sources of failure. An individual estimate can
fall outside its tolerance, and minimum finding can fail to reach its target.
The planner splits the per-event failure budget between these two sources, with
$\delta=\delta_{\rm path}/T_{\rm path}$. Throughout, $D=|I|$ is the number of
inactive features and $N=2^{\max(1,\lceil\log_2D\rceil)}$ is the padded address
count. Keys are ordered so that smaller is better, and padded addresses
receive the largest key and are never valid outputs.

The good-only estimator keeps, at each address, the outcomes that meet the
error tolerance and renormalises their probabilities. Every estimate in this
reference search meets the tolerance.

Because every estimate carries error, the search targets a set of acceptable
keys rather than a single best one. Let $v_j$ denote the true keys,
$v^*=\min_jv_j$, and suppose every good estimate has error at most $e$. The
\emph{acceptable set} consists of the real addresses whose estimated keys are
at most $v^*+e$. It always contains the good estimate of a minimiser, so its
probability mass $p_0$ in the normalized good-only distribution is at least $1/N$. In the implemented estimator, the acceptable good mass is at least $(1-\delta_2)/N$ under the per-address failure bound below. Any good outcome in the acceptable set has true key
at most $v^*+2e$.

The controller runs adaptive minimum finding with a growth factor $8/7$, a cap
of $2\lceil\sqrt N\rceil$ amplification steps, and a direct probe before each
amplified trial. It performs $R=\lceil\log_2(2/\delta)\rceil$ independent
restarts, each allowed $\lceil164\sqrt N\rceil$ estimator applications. Its
reflection acts on every estimator preparation wire, including retained
workspace, so it reflects the full prepared distribution.

Finally, for each address $j$, let $P_j$ project onto the outcomes whose
estimate meets the error tolerance. The initialized estimator output then
splits into a good and a bad component,
\[
 A\lvert j,0\rangle=\lvert j\rangle
 \left(\sqrt{1-p_j}\,\lvert g_j\rangle+\sqrt{p_j}\,\lvert b_j\rangle\right),
\]
where $\lvert g_j\rangle$ and $\lvert b_j\rangle$ are orthogonal unit vectors
with $P_j\lvert g_j\rangle=\lvert g_j\rangle$ and $P_j\lvert b_j\rangle=0$, and
$p_j$ is the probability of a bad estimate.
\begin{proposition}[Failure budget of the composed search]\label{prop:search-budget}
Let $K=R\bigl(\lceil164\sqrt N\rceil+4\lceil\sqrt N\rceil\bigr)$ and
$t=\delta/(2K)$. If every estimator call has bad-outcome weight
$p_j\le\delta_2$, where $\delta_2\le t^2(1-t^2/4)$, then under ideal unitaries
the search makes at most $K$ estimator and inverse-estimator calls and fails
to return a good outcome in the acceptable set with~probability~at~most~$\delta$.
\end{proposition}

\begin{proof}
Appendix~\ref{app:search-constants} proves that the good-only search uses
at most $K$ calls and fails with probability at most $\delta/2$.

\emph{Bad estimates.} Define a block-diagonal unitary $W$ that rotates each
estimator output to its normalized good component and acts as the identity
outside the span of $\lvert g_j\rangle,\lvert b_j\rangle$. In that span the
rotation angle is $\theta_j=\arcsin\sqrt{p_j}$, so the eigenphases of $W$ are
$\pm\theta_j$, and the idealised call $\widetilde A=WA$ satisfies
\[
 \begin{aligned}
 \|\widetilde A-A\|_{\mathrm{op}}
 &=\|W-I\|_{\mathrm{op}}=\max_j 2\sin(\theta_j/2)\\
 &=\max_j\sqrt{2\bigl(1-\sqrt{1-p_j}\bigr)}\\
 &\le\sqrt{2\bigl(1-\sqrt{1-\delta_2}\bigr)}=:\rho(\delta_2).
 \end{aligned}
\]
The same bound applies to controlled calls and inverses. Purify the adaptive controller by retaining measurement outcomes and random choices in transcript registers and conditioning later operations on that transcript. Arrange the execution in $K$ call slots, each applying the estimator, its inverse, or the identity according to the transcript. After termination all remaining slots apply the identity. Replacing the call slots one at a time and using the triangle inequality gives final-state
vector distance at most $K\rho(\delta_2)$ between the implemented and ideal
circuits. For any measured event, the probability difference is at most the
trace distance of these pure states, which is no greater than their vector
distance. The condition $\delta_2\le t^2(1-t^2/4)$ gives $\rho(\delta_2)\le t$,
so the estimation contribution is at most $Kt=\delta/2$. Adding the
ideal-search failure $\delta/2$ gives total~failure~at~most~$\delta$.
\end{proof}

This is a circuit-level error budget under the stated ideal-unitary model;
synthesis error and hardware noise require separate
budgets.

We now bound the error in the joining keys themselves. Fix an active set and
a tolerance $0<\epsilon<1$, and assume $|b_i|\le\alpha<1$ for every inactive
feature. The quantity being searched is the joining value
$J_i=|a_i|/(1-\operatorname{sgn}(a_i)b_i)$, and the best value is
$J_*=\max_iJ_i$.

The analysis needs a lower bound on $J_*$. Let
$\nu_a=\|X_I\|_{\max}\|r\|_1$ be the scale of the residual correlations. A
supplied constant $\gamma\in(0,1]$ bounds the largest normalised correlation
$\max_i|a_i|/\nu_a$ from below, and we assume this gives
$J_*\ge J_{\rm low}=\gamma\nu_a/(1+\alpha)>0$.

The estimator returns a decoded numerator $\widehat a_i$ and a clipped
denominator $\widehat b_i$. On the good-estimation event, these satisfy
$|\widehat a_i-a_i|\le e_a$ and $|\widehat b_i-b_i|\le e_b$ for every real
address, and the quotient register holds every decoded value without
overflow. In the implemented fixed-point plan with $S=2^f$, the error $e_a$
combines QAE error with numerator rounding of at most $1/(2S)$, and $e_b$
combines QAE error with denominator rounding and clipping of at most
$3/(2S)$.

The estimated joining value is
$\widehat J_i=|\widehat a_i|/(1-\operatorname{sgn}(\widehat a_i)\widehat b_i)$,
with the convention $\operatorname{sgn}(0)=1$. The search key is the integer
that reverses the order of $\lfloor2^{f_{\rm out}}\widehat J_i\rfloor$, so the
smallest key corresponds to the largest estimated joining value.

\begin{proposition}[Error budget for approximate joining keys]\label{prop:joining-key-error}
Under these assumptions, suppose the estimator plan satisfies
\[
 \frac{e_a}{(1-\alpha)J_{\rm low}}
 +\frac{e_b}{1-\alpha}
 +\frac{2^{-f_{\rm out}}}{J_{\rm low}}
 \le \kappa,
 \qquad \kappa=\frac{\epsilon}{2(1+\alpha)}.
\]
Then the following hold:
\begin{enumerate}
 \item[(i)] every good real-address key corresponds to a joining-value
 estimate within $\kappa J_*$ of its exact value;
 \item[(ii)] under the conditions of Proposition~\ref{prop:search-budget},
 with probability at least $1-\delta$ the search returns a feature with
 joining value at least $(1-\epsilon/(1+\alpha))J_*$;
 \item[(iii)] the implemented certified early-stop rules preserve this
 guarantee.
\end{enumerate}
\end{proposition}

\begin{proof}
(i) Both the exact and clipped denominators are at least $1-\alpha$. For fixed
clipped $\widehat b_i$, the function $a\mapsto |a|/(1-\operatorname{sgn}(a)\widehat b_i)$
is continuous, including at zero, and has slopes of magnitude at most
$(1-\alpha)^{-1}$. Changing the numerator therefore changes the ratio by at
most $e_a/(1-\alpha)$, even if its sign changes. Holding the exact numerator
fixed, changing the denominator estimate changes the ratio by at most
$J_i e_b/(1-\alpha)$. Since $J_i\le J_*$ and $J_*\ge J_{\rm low}$, the ratio before key
quantisation differs from $J_i$ by at most
\[
 J_*\left(\frac{e_a}{(1-\alpha)J_{\rm low}}+\frac{e_b}{1-\alpha}\right).
\]
Flooring the scaled value to an integer key adds less than
$2^{-f_{\rm out}}\le J_*2^{-f_{\rm out}}/J_{\rm low}$, and the plan inequality gives the
radius $\kappa J_*$.

(ii) In the good-only distribution, the acceptable set has probability mass
at least $1/N$, and a good result in that set has
true value at least $J_*-2\kappa J_*$. Substituting $\kappa$ gives the stated
factor~\cite{Doriguello2025}, and Proposition~\ref{prop:search-budget} bounds
the failure probability~by~$\delta$.

(iii) The first rule stops at the smallest possible register key, which is
then the minimum of the good-only output distribution. The second rule uses $U\ge J_*$ and
an advertised error $E\le\kappa U$, and stops only if the value decoded from the
measured key obeys $\widehat J\ge U-E$. By~(i),
\[
 J_j\ge U-E-\kappa J_*\ge(1-\kappa)U-\kappa J_*
 \ge(1-2\kappa)J_*.
\]
Both rules are valid in the good-only search, so
Proposition~\ref{prop:search-budget} controls their implemented failure
probability. Synthesis and floating-point planning errors remain separate
from this ideal-unitary statement.
\end{proof}

\subsection{Sampling bounds for the dequantised selector}\label{sec:algo4-theory}

Doriguello \emph{et al.} replace the quantum joining search with classical
importance sampling~\cite[Sec.~4.3]{Doriguello2025}. Their Theorem~28 assumes
classically samplable data and bounds $\alpha_A<1$ and $\gamma_A>0$ valid
for all active sets up to the kink budget $T$. With probability at least
$1-\delta_{\rm path}$, the source algorithm returns a continuous
piecewise-linear path with at most $T$ kinks and Lasso objective error at
most $\lambda\epsilon\|\widetilde\beta(\lambda)\|_1$.

For nonzero $v\in\{r,s\}$, draw each row $k$ with probability
$|v_k|/\|v\|_1$ and average $\|v\|_1\operatorname{sgn}(v_k)X_{ki}$
to estimate $X_i^{\mathsf T}v$ without bias. With $M=\|X\|_{\max}$,
$q_v=\lceil2\epsilon_v^{-2}\ln(2/\delta')\rceil$ draws give error at most
$\epsilon_v M\|v\|_1$ with probability at least
$1-\delta'$ by Hoeffding's inequality~\cite[Lemma~14]{Doriguello2025}.
The implementation shares multinomial counts across features and skips
sampling for a zero vector.

For the sampled set $S$, use
$\delta'=\delta_{\rm path}/(2T\max\{1,|S|\})$.
A union bound over correlations and features, conditional on the history,
and then over $T$ steps gives total failure at most $\delta_{\rm path}$.
We use
\[
\begin{aligned}
\epsilon_r&=\frac{\epsilon\gamma_A(1-\alpha_A)}{8(1+\alpha_A)^2},\\
\epsilon_s&=\frac{\epsilon(1-\alpha_A)}{8(1+\alpha_A)M\|s\|_1}
\qquad (\|s\|_1>0).
\end{aligned}
\]
The norms $\|r\|_1$ and $\|s\|_1$ are known exactly once the vectors are
written to the sampling memory, so the implementation uses them directly
rather than through a bound in terms of $X_A^+$. The resulting constants
are sufficient for the accuracy used in the analysis of Theorem~28, as the
following proposition shows.

\begin{proposition}[Sampling accuracy for Algorithm 4]\label{prop:algo4-samples}
Fix a path state with $0<\epsilon<1$, $|b_i|\le\alpha_A<1$ for every
$i\in I$, and $\max_{i\in I}|a_i|\ge\gamma_A M\|r\|_1>0$.
Let $J_i$ be the joining value in~\eqref{eq:sign-consistent-join} and
$J_*=\max_{i\in I}J_i$. Suppose each sampled correlation satisfies
\[
\begin{aligned}
 |\widehat a_i-a_i| &\le \epsilon_r M\|r\|_1,\\
 |\widehat b_i-b_i| &\le \epsilon_s M\|s\|_1 \qquad (\|s\|_1>0),
\end{aligned}
\]
with $\widehat b_i=b_i=0$ when $s=0$. Then the following hold:
\begin{enumerate}
 \item[(i)] Every sampled feature satisfies
 $|\widehat J_i-J_i|\le\epsilon J_*/(2(1+\alpha_A))$.
 \item[(ii)] If all inactive features are sampled, a maximiser $j$ of the
 estimates satisfies $J_j\ge(1-\epsilon/(1+\alpha_A))J_*$.
\end{enumerate}
\end{proposition}

\begin{proof}
The overlap bound gives $J_*\ge\gamma_A M\|r\|_1/(1+\alpha_A)$.
Thus $e_a\le\epsilon(1-\alpha_A)J_*/(8(1+\alpha_A))$ and
$e_b\le\epsilon(1-\alpha_A)/(8(1+\alpha_A))$. The exact and estimated
denominators are at least $7(1-\alpha_A)/8$ for either sign. At fixed
estimated $b_i$, the joining value as a function of $a_i$ is continuous
at zero and has slopes bounded in magnitude by $8/(7(1-\alpha_A))$.
Changing the numerator therefore contributes at most
$8e_a/(7(1-\alpha_A))$. With the exact numerator fixed, changing the
denominator contributes at most $8J_i e_b/(7(1-\alpha_A))$.
Their sum is at most $2\epsilon J_*/(7(1+\alpha_A))$, which is below
$\epsilon J_*/(2(1+\alpha_A))$. When every feature is sampled,
comparing the estimate of a true maximiser with the largest estimate
loses at most twice this error radius.
\end{proof}

After a drop, the removed feature's same-sign root equals the crossing
knot on the exact path. Rescaling a sampled value near that root can
trigger immediate readmission. For the next segment the implementation
excludes the dropped feature from $S$, computes both roots in $O(n)$,
and compares them without rescaling. It considers positive roots
strictly below $\lambda_t(1-10^{-9})$, which filters roots at or
numerically near the current knot.

\section{Experimental Methodology}\label{sec:methods}

The experiments use separate procedures for the exact and approximate selectors. We distinguish complete adaptive circuit simulations from component tests, classical emulation, and analytical resource accounting.

\subsection{Test instances and classical references}

Complete adaptive simulations of Algorithm~2 use a synthetic Gaussian instance with $n=12$ observations and $d=20$ features, generated with NumPy's default random generator and seed $3$, drawing $X$ before the independent Gaussian response $y$. The arrays are converted to float32 for the controller. No centring, column normalisation, or intercept is used. Feature indices in the experimental tables start at zero; a kink denotes an event after classical initialisation. The encoded selector uses $f=g=1$ and a path failure budget $\delta_{\rm path}=0.1$. We compare nearest-rounded and outward-rounded admission bounds. At each completed path event, the measured feature and value are recorded. The circuit output is compared with an independent fixed-point emulator implementing the same encoded arithmetic and admission rule.

Path-agreement experiments use 180 synthetic designs: dimensions $(n,d)\in\{(12,20),(16,30),(20,40)\}$, independent or AR(1)-correlated Gaussian columns with correlation parameter $\rho\in\{0,0.5\}$, and seeds $0,\ldots,29$ for each dimension-correlation pair. All Gaussian draws are standard normal. The response is independent Gaussian noise; $X$ is drawn before $y$ using the same generator as the complete-simulation fixture. For each design, the fixed-point path is evaluated at $f\in\{8,12,20\}$ with $g=1$, comparing an outward-rounded upper-knot bound with an exact-rational upper-knot comparison. We score the ordered sequence of event types and feature indices for up to ten events, including coefficient crossings. The reference is a float32 classical controller with ridge parameter $10^{-5}$, tolerance $10^{-7}$, and admission threshold $10^{-4}$. The diagonal ridge stabilises the active Gram solves, so this is a numerical implementation reference, rather than an exact-arithmetic solution of the unmodified Lasso objective. Admission uses a gap $\max(10^{-4},1000\varepsilon_{32}\max(1,|\lambda_t|))$, where $\varepsilon_{32}$ is float32 machine precision. Knot and coefficient errors are evaluated separately on paths whose event sequences agree; coefficient errors are normalised by the largest reference coefficient. Coefficient-sign agreement is evaluated after the same normalisation and rounding to nine decimal places.

In the exact-rational mode, carried joining knots remain rational. Initial and post-crossing knots are rounded outward on a $2^{-16}$ grid, leaving a residual admission window narrower than $2^{-16}$ relative to those floating-point knots. On the segment immediately after a coefficient drops, its same-sign root is the crossing knot itself. To prevent encoding from causing an immediate rejoin, the controller excludes that feature from quantum search and evaluates only its opposite-sign root classically on the same encoding, at $O(n)$ cost. The float32 reference instead suppresses both roots near the crossing. The rules can differ if the opposite-sign root is the next event.

The upper-bound diagnostic uses the same 180 designs and ten join-only steps per design. It follows reference trajectories without processing crossings and compares the two rounded upper bounds with the unrounded reference joining values; it does not simulate a quantum path. The oracle audit uses a separate 50-design suite and all incumbent values reachable at its tested reference states.

\subsection{Quantum simulation and verification procedures}

We simulate complete adaptive runs of Algorithm~2 on CPU using the matrix-product-state (MPS) method in Qiskit Aer~\cite{QiskitRelease2024,QiskitAer2024}.  Oracle-level checks compare basis-state circuit propagation with the fixed-point specification, including the output registers and restoration of temporary workspace. Complete adaptive simulations test repeated selector calls together with incumbent updates, while the fixed-point emulator provides a separate reference for the circuit's defined arithmetic.

For Algorithm~3, we simulate complete paths on structured exact-phase fixtures. For the windowed estimator, component circuits are compared with their predicted phase distributions and their inverses are checked for state restoration. On a separate stochastic-window instance, the quantum selector determines one joining event in a complete path. Stochastic minimum finding on additional test cases is evaluated compositionally. Estimator outcome distributions are propagated through the reversible decoding and key-generation logic, and the adaptive search controller is sampled from the corresponding amplitude-amplified distributions. Phase outcomes with probability at most $10^{-13}$ are assigned to the worst key; the recorded discarded mass is propagated to a worst-case total-variation bound for the whole search. We verify the amplitude-amplification distributions using small search circuits. The compositional trials use selector seeds $0,\ldots,999$ on each test case.

\subsection{Baselines and evaluation measures}

The fixed-point emulator uses the same encoded inputs. accumulator arithmetic, comparison rules, and admission representations as the quantum oracle. It serves as the baseline for circuit correctness. The float32 controller is a separate baseline for numerical path agreement. We compare event sequences first, then compare knots, coefficient signs, and coefficient values where the event sequences agree.

For the approximate paths, write $\xi=y-X\beta$ for the current residual and define the verification support $A_{\rm chk}=\{j:|\beta_j|>10^{-8}\}$. At every knot and at fractions $1/4$, $1/2$, and $3/4$ of each nonzero-length segment, the numerical approximate-KKT check tests
\begin{equation}
\begin{aligned}
 (1-\epsilon)\lambda&\le\operatorname{sgn}(\beta_j)X_j^{\mathsf T}\xi\le\lambda
 &&(j\in A_{\rm chk}),\\
 |X_j^{\mathsf T}\xi|&\le\lambda &&(j\notin A_{\rm chk}),
\end{aligned}
\end{equation}
with absolute violation tolerance $10^{-8}$. Let $P_\lambda$ be the primal objective in~\eqref{eq:lasso-objective}. For a feasible dual vector $\omega$, define
\begin{equation}
 D(\omega)=y^{\mathsf T}\omega-\tfrac12\|\omega\|_2^2,
 \qquad \|X^{\mathsf T}\omega\|_\infty\le\lambda.
\end{equation}
The checker scales $\xi$ to dual feasibility with a small floating-point safety margin; at $\lambda=0$, it uses the least-squares residual. It tests $P_\lambda(\beta)-D(\omega)\le\epsilon\lambda\|\beta\|_1+10^{-8}$, accepting dual-feasibility violation at most $10^{-10}\max(1,\lambda)$. Weak duality makes this gap an upper bound on suboptimality when feasibility holds exactly. 

For the approximate selector, evaluation records the selected feature and joining-value key, whether the measured result satisfies the configured acceptance condition, and the number of candidate-oracle applications and Grover iterations. Estimator tests compare phase-outcome distributions and restoration under inverse circuits. For compositional search tests, selected-outcome distributions and acceptance are calculated from the estimator and search models.

\subsection{Resource-counting conventions}

Toffoli counts follow the convention of Section~\ref{sec:resource-model} and are taken from the circuits we generate. Logical widths exclude decomposition ancillas. The precision and feature-count figures use a first-step resource fixture with seed~3, constructed in float64. The logical-AND curve in Fig.~\ref{fig:toffoli-sweeps} is a Qualtran estimate of the arithmetic with measurement-based uncomputation~\cite{Gidney2018,QualtranSoftware}, plotted on the same scale as the Toffoli counts. The unary-iteration and QROAM values are analytical estimates under their lookup models. Circuit generation, data encoding, and the scans that choose register widths are classical preprocessing and are excluded from the per-oracle counts. The selector is never given a precomputed table of joining values or the maximising feature.

\section{Results and Discussion}\label{sec:results}

\subsection{Finite precision changes the selected path}

We first separate data quantisation from admission-bound representation. In 1,800 classical join-only decisions, nearest rounding of a one-bit upper bound excluded the reference join in 176 cases (9.8\%). Outward rounding excluded none, but admitted a value at or above the current knot in 36 cases (2.0\%). These counts come from classical path diagnostics and exhibit the two distinct effects described by Proposition~\ref{prop:upper-bound-representation}. Rounding down removes admissible candidates, where as rounding up admits inadmissible candidates. Increasing $f$ does not remove an error caused by the separate $g$-bit admission grid. The path comparison with crossings gives the same distinction at higher data precision. Table~\ref{tab:path-agreement} reports complete event-sequence agreement against the float32 reference for 180 paths, each scored for up to ten events. The path counts come from classical fixed-point emulation. 

\begin{table}[t]
\centering
\caption{Complete event-sequence agreement with the float32 reference on 180 paths, for up to ten events per path. Both methods use $g=1$; the comparison changes the representation of the carried upper knot.}
\label{tab:path-agreement}
\small
\begin{tabular}{lccc}
\toprule
Upper-knot comparison & $f=8$ & $f=12$ & $f=20$\\
\midrule
Outward-rounded grid & 101/180 & 133/180 & 135/180\\
Exact rational & 118/180 & 174/180 & 179/180\\
\bottomrule
\end{tabular}
\end{table}

At $f=20$, exact-rational upper-knot comparison agrees with the reference event sequence on 179 of 180 paths. On each matching paths, coefficient signs agree at every knot at the stated numerical resolution, and the largest relative knot and coefficient errors are below $3.3\times10^{-5}$. At $f=8$, the relative errors reach 7\% for knots and 9\% for coefficients under exact-rational upper-knot comparison; three matching event sequences contain a coefficient-sign discrepancy under that same rule. The sufficient-precision result in Theorem~\ref{thm:sufficient-precision} explains why denominator separation and the selection margin matter to data precision. Proposition~\ref{prop:necessary-precision} gives a worst-case reason that margin dependence cannot be removed in the stated encoding-only model.

\subsection{Complete simulations of the exact selector}

We simulated complete adaptive searches on the $12\times20$ Gaussian instance at $f=g=1$ and $\delta_{\rm path}=0.1$. Table~\ref{tab:exact-runs} shows the selected joins for each admission rule. The quantum selections match the independent fixed-point emulator, including the different third decision. The first kink was run once and its checkpoint reused for the later run.

\begin{table}[t]
\centering
\caption{Complete adaptive matrix-product-state simulations and their fixed-point emulator sequences on the $12\times20$ instance. Entries give feature (joining value).}
\label{tab:exact-runs}
\small
\begin{tabular}{lccc}
\toprule
Admission rule & Kink 1 & Kink 2 & Kink 3\\
\midrule
Nearest grid & 6 (6.0) & 0 (4.25) & 18 (3.0)\\
Outward grid & 6 (6.0) & 0 (4.25) & 1 ($25/6$)\\
\bottomrule
\end{tabular}
\end{table}

The differing third choices follow from the admission rules. The outward-grid run has a final record. For the nearest-grid run, the archive retains a checkpoint after kink~1 and recovered transcript excerpts for kinks~2 and~3. Separately, exact basis-state propagation checked 52,666 oracle instances across 50 Gaussian designs and all reachable incumbent values at the tested reference states. The marks agreed with the encoded interval test of Lemma~\ref{lem:comparator} on all 1,561,280 feature addresses, and the temporary registers were restored. These checks complement the adaptive simulations: basis-state propagation checks oracle action over the tested inputs, while the MPS runs exercise the search dynamics.

\subsection{Arithmetic and data-access costs}\label{sec:resource-results}

Table~\ref{tab:arithmetic-summary} isolates three points from the emitted-circuit precision sweep. The efficient column is a compiled variant using Cuccaro ripple-carry adders~\cite{Cuccaro2004} (Fig.~\ref{fig:circ-arith}(c)). Its matrix lookup is unchanged, while known row-vector values are folded into arithmetic. Exact basis-state propagation confirms identical accumulators and marks for both variants at $f=1,\ldots,8$ on this $12\times20$ fixture; multi-instance checks cover $f=1,\ldots,6$. The reduction reflects two changes: the ripple-carry adders and the use of classical constants for known row-vector values. It applies to this oracle construction and does not eliminate matrix-lookup cost. The exact multiply--accumulate count of Theorem~\ref{thm:precision-cost} and separate exact comparator counts reproduce the corresponding counts in all 66 archived precision-sweep circuits, comprising 48 grid settings and 18 exact-bound settings. Proposition~\ref{prop:component-cost} gives upper bounds for the comparator and lookup costs.

\begin{table}[t]
\centering
\caption{Toffoli counts for one emitted oracle on the $12\times20$ first-step instance. Efficient arithmetic is compiled; counts include its unchanged matrix lookup.}
\label{tab:arithmetic-summary}
\small
\begin{tabular}{r r r r}
\toprule
$f$ & As built & Efficient arithmetic & Reduction\\
\midrule
1 & 20,102 & 4,958 & $4.1\times$\\
5 & 309,642 & 9,686 & $32.0\times$\\
8 & 992,142 & 13,494 & $73.5\times$\\
\bottomrule
\end{tabular}
\end{table}

\begin{figure*}[t]
\centering
\includegraphics[width=0.47\textwidth]{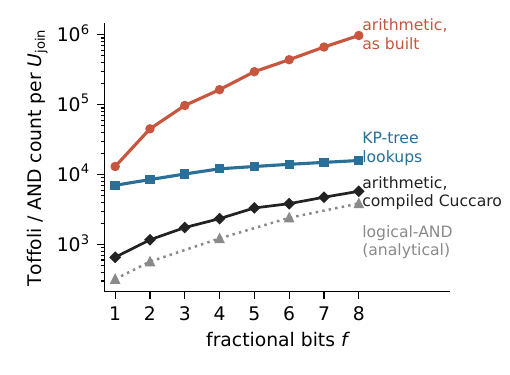}\hfill
\includegraphics[width=0.47\textwidth]{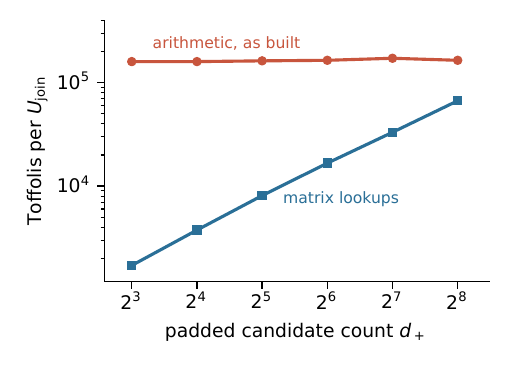}
\caption{Toffoli-count sweeps for one joining oracle. Left: dependence on data precision, separating as-built arithmetic, compiled ripple-carry arithmetic, lookup, and the analytical logical-AND estimate with measurement-based uncomputation. Right: dependence on padded candidate count at fixed $n$ and $f$. Arithmetic varies modestly with input-dependent register widths; matrix lookup grows approximately linearly. Emitted-circuit counts and analytical estimates are distinguished in the source curves.}
\label{fig:toffoli-sweeps}
\end{figure*}

Figure~\ref{fig:toffoli-sweeps} shows how the Toffoli count changes with precision and with the number of features. With $n=12$ and $f=4$ fixed, the matrix lookup grows from 1,712 to 66,728 Toffolis as the padded candidate count goes from 8 to 256. A fit gives an exponent of 1.05, close to the linear growth proved in Theorem~\ref{thm:tree-routing-cost}. We also estimated the cost of QROAM, an alternative lookup, analytically at $d=20$. For $f\in\{1,3,5,8\}$, it needs at most up to 4 times fewer gates for the matrix lookup than our tree lookup, and uses at least 8 more qubits.

\subsection{Approximate-selector results and validation boundary}

Appendix~\ref{app:fixtures} gives the matrices and vectors for the fixtures in this subsection. On three structured exact-phase fixtures, five complete paths per fixture ran with the Algorithm~3 planner, estimator, approximate selector, and classical controller. All fifteen runs selected the reference features and signs, reached the exact least-squares coefficients, and passed the recorded approximate-KKT and primal--dual gap checks. The largest trial widths ranged from 53 to 65 qubits.

The windowed phase-estimation components were assessed by a numerical tail sweep over 75 window settings and 4,501 phases per setting; the largest observed tail was below 0.18 times the $4\cdot4^{-k}$ bound in Lemma~\ref{lem:window-tail}. The planner uses the more conservative failure bound $5\cdot4^{-k}$. Statevector distributions for the window preparation, controlled powers, and inverse QFT agreed with the analytic distribution to within $4.3\times10^{-15}$ in the archive. On a separate Gaussian $n=3,d=2$ component, the per-feature phase distribution had total variation distance $4\times10^{-14}$ from its analytic target in the archive.

A separate complete stochastic-window path used $n=2,d=3$, $\epsilon=0.5$, and total failure budget $\delta=0.1$. It executed one quantum-selected join with a stochastic numerator estimate. Its direction correlations are zero, so no denominator estimator was required. The selected feature was 1; the run recorded knots $(2,1.96875,0)$ with coefficients $(2,63/64,0)$. Its two sampled search circuits used zero Grover iterations because a supplied norm certificate allowed termination after sampling.

Finally, stochastic minimum finding on three $n=2,d=4$ fixtures was evaluated compositionally, without executing the complete 91--94-qubit selectors. Table~\ref{tab:stochastic-selection} reports the exact joining value of each returned feature, rather than the measured integer key. All fixtures use $\epsilon=0.25$, $\delta=0.1$, $\alpha=0$, and zero direction correlations. Two of fixture C's four features fall below the acceptance threshold $0.5892$; in A and B every feature satisfies the multiplicative acceptance criterion, so their acceptance rates alone do not discriminate the search.

\begin{table}[t]
\centering
\caption{Compositional stochastic selection, 1,000 trials per fixture. Values are recomputed joining values of returned features. The last column is the acceptance rate for uniform feature selection.}
\label{tab:stochastic-selection}
\small
\begin{tabular}{l l r r}
\toprule
Case & Returned value (frequency) & Accepted & Uniform\\
\midrule
A & 0.78560 (1,000) & 100\% & 100\%\\
B & 0.78560 (858); 0.78424 (142) & 100\% & 100\%\\
C & 0.78560 (1,000) & 100\% & 50\%\\
\bottomrule
\end{tabular}
\end{table}

Searches used approximately 1,653 of the 1,680 allowed preparation-or-inverse applications on average. The discarded phase mass was below $1.9\times10^{-13}$ per feature; its archived bound on whole-search total variation was at most $1.01\times10^{-3}$. The small-circuit amplification model agreed with statevector probabilities to below $7\times10^{-15}$. These tests support the compositional model on the stated fixtures, including amplified stochastic search.

\subsection{The dequantised baseline}\label{sec:algo4}

Algorithm~4 of Doriguello \emph{et al.} uses the approximate path
controller with classical importance sampling~\cite[Sec.~4.3,
Thm.~28]{Doriguello2025}. To estimate $a_i$, it samples rows with
probabilities proportional to $|r_k|$ and averages the signed matrix
entries scaled by $\|r\|_1$. For $b_i$, it uses the corresponding
distribution and scale for $s$. The controller rescales the selected
joining estimate by $(1-\epsilon/(1+\alpha_A))^{-1}$ and caps the next
knot at $\lambda_t$. We set the sampling budgets from the accuracy that Theorem~28 requires of
the estimated joining values. Because $\|r\|_1$ and $\|s\|_1$ are known
exactly once the path vectors are written to the sampling memory, we used
these norms directly in the sample counts (Section~\ref{sec:algo4-theory}), and
computed the input bounds $\alpha_A$ and $\gamma_A$ for each visited active
set. Appendix~\ref{app:algo4} gives the pseudocode.

The archived runs cover the $12\times20$ circuit fixture and
$10{,}000\times20{,}000$ Gaussian designs with pure noise, a 20-sparse
coefficient vector with noise, or a response supported on 20 rows.
For runs that covered a positive-length interval, the numerical
approximate-KKT and duality-gap checks passed at every scored point.
The maximum relative objective error decreased as $\epsilon$ decreased
on each fixture over the settings with positive coverage. At
$\epsilon=0.5$, all 40 joining updates in each pure-noise and row-supported-response
trial occurred at the initial knot. The cap produces a zero-length
update when the rescaled joining estimate reaches or exceeds the current
knot. Equation~\eqref{eq:approximate-next-knot} gives the same condition
for Algorithm~3: the knot stays at $\lambda_t$ if the recomputed joining
value $J_j$ is at least $c_\epsilon\lambda_t$. Thus recomputing the selected
value can still lead to a zero-length update.

The prescribed repeated-sample query budgets per step were about
$3.6\times10^3$ to $3.7\times10^9$ times the entry reads of the exact
classical joining scan. These ratios count repeated draws in the
sampling protocol. The implementation aggregates repeated draws and
accounts separately for the scans used to compute the input bounds.
For the pure-noise design, $\gamma_A$ ranged from 0.007 to 0.010.
The row-supported response raised it to about 0.03--0.10
and reduced the prescribed query ratio about fifteenfold at matched
$\epsilon$. The prescribed sample-query budget exceeded the exact scan's entry-read count in every tested configuration.

\subsection{Discussion}

Arithmetic optimisation reduced the oracle's Toffoli count by a factor of up to
$74$, leaving matrix lookup as the dominant cost in the optimised
circuit. The emitted lookup grows linearly with the candidate count,
and Theorem~\ref{row-lookup-lower} shows that large lookup costs also
arise on hard instances within the broader measurement-free row-lookup
model. Precision poses a separate constraint. Exact-rational comparison
raised event-sequence agreement from 135 to 179 of 180 tested paths at
$f=20$ by removing rounding of carried joining bounds.
Proposition~\ref{prop:necessary-precision} shows why the decision margin
still matters in the worst case for a selector that sees only quantised
data.

The dequantised baseline exposes two costs of using approximate joining
values. Its prescribed sampling budgets exceeded the reads of an exact
scan on every tested design, and its rescaling and cap produced
zero-length updates when the selected joining value was sufficiently
close to the current knot. Algorithm~3 uses the same knot update, so
this behaviour can occur even when the selected column is evaluated
exactly. The circuit counts and classical query budgets thus identify
concrete barriers to improving on exact selection in the evaluated
settings.

\subsection{Limitations}\label{sec:limitations}

\emph{Data loading.} The evaluated circuits do not demonstrate a
practical quantum advantage. At fixed row count, precision, and
confidence, explicit tree lookup makes the search cost $\Theta(D^{3/2})$
for $D$ candidate features, compared with linear dependence on $D$
for a classical scan. Corollary~\ref{cor:lookup-scaling} gives the
lookup scaling needed to improve this exponent.
Theorem~\ref{row-lookup-lower} gives a lower bound for the broader
measurement-free row-lookup model, so the obstacle extends beyond
our builder. The dequantised baseline likewise had larger prescribed
query budgets than exact classical selection on the tested designs
(Section~\ref{sec:algo4}).

\emph{Numerical precision.} Encoding can change the order of joining
candidates, and rounding an admission bound can change which candidates
are eligible. Theorem~\ref{thm:sufficient-precision} gives sufficient
precision for one decision based on the denominator separation and
decision margin. Proposition~\ref{prop:necessary-precision} shows that
the margin dependence cannot be removed in the worst case. Exact-rational
comparison removes rounding of carried
joining bounds and raised agreement with the float32 reference from
135 to 179 of the 180 tested paths at $f=20$.

\emph{Hardware and qubit requirements.} The study reports logical
resources. The default exact oracle alone costs roughly $2\times10^4$
to $10^6$ Toffolis at the settings in Table~\ref{tab:arithmetic-summary}.
The prescribed exact search uses
$\Theta(\sqrt D\log(T_{\rm path}/\delta_{\rm path}))$ search units under
the assumptions of Theorem~\ref{thm:tree-routing-cost}. Charging the oracle
cost across that budget motivates fault-tolerant execution. For Algorithm~3, the largest
structured trials used 53--65 logical qubits, and the stochastic
selectors required 91--94 before decomposition ancillas. Full-circuit
simulation of the stochastic selectors at these widths exceeded the
simulation resources used here, so we tested stochastic amplification
compositionally. End-to-end
execution with amplification and both correlations estimated
stochastically remains untested.

\section{Conclusion}\label{sec:conclusion}

This study connects reversible joining circuits for the quantum pathwise Lasso with the numerical conditions and data-access costs required to use them. The exact comparator is faithful to its encoded inputs and represented bounds. Sufficient data precision depends on denominator separation and decision margins, while a complementary indistinguishability construction establishes worst-case necessity of the margin dependence. Exact-rational comparison removes rounding of carried bounds, with a cost determined by their bit lengths.

The resource results distinguish the emitted tree architecture from a broader, explicitly restricted row-lookup model. Arithmetic optimisation reduces the cost of the implemented oracle, while explicit data loading remains material to its scaling. For the approximate selector, the windowed estimator and accumulated-error analysis give a guarantee for one joining decision under the stated assumptions. The circuit counts show how explicit loading offsets the feature-search query savings, and the dequantised baseline used larger prescribed query budgets than the exact classical scan on the tested designs.

\appendices
\raggedbottom
\section{Published Algorithm 2}\label{app:original-algorithm2}
Pseudocode adapted from Doriguello \textit{et al.}~\cite[Sec.~4.1]{Doriguello2025}.\par\nopagebreak
\noindent\begin{minipage}{\columnwidth}
\fontsize{8.5}{10.4}\selectfont
\DontPrintSemicolon
\SetKwInput{PathInput}{Input}
\SetKwInput{PathOutput}{Output}
\setcounter{algocf}{1}
\csname @twocolumnfalse\endcsname
\begin{algorithm}[H]
\caption{Simple quantum LARS}

\PathInput{$X\in\mathbb R^{n\times d}$, $y\in\mathbb R^n$,
$T\in\mathbb N$, and $\delta_{\rm path}\in(0,1)$.}
\PathOutput{Knots of the exact path under the source assumptions.}
$A\gets \operatorname*{arg\,max}_{j\in[d]}|X_j^{\mathsf T}y|$,
$I\gets[d]\setminus A$\;
$\lambda_0\gets\|X^{\mathsf T}y\|_\infty$,
$\widehat\beta(\lambda_0)\gets0$, $t\gets0$\;
\While{$I\ne\varnothing$ and $t\le T$}{
Set $\eta_A=\operatorname{sgn}\left(X_A^{\mathsf T}(y-X_A\widehat\beta_A(\lambda_t))\right)$.\;
$\mu\gets X_A^+y$.\;
$\theta\gets (X_A^{\mathsf T}X_A)^+\eta_A$.\;
Compute $r=y-X_A\mu$ and $s=X_A\theta$ classically and load them into QRAM.\;
$\Lambda_{i,\pm}\gets X_i^{\mathsf T}r/(\pm1-X_i^{\mathsf T}s)$ for $i\in I$\;
$C_i\gets(\mu_i/\theta_i)\mathbf 1[\mu_i/\theta_i\le\lambda_t]$ for $i\in A$\;
$i_{\rm cross}\gets\operatorname*{arg\,max}_{i\in A} C_i$,
$\lambda_{\rm cross}\gets C_{i_{\rm cross}}$\;
Use D\"urr--H\o{}yer minimum finding to obtain the maximising
inactive feature $i_{\rm join}$ and its joining value $\lambda_{\rm join}$,
with failure probability at most $\delta_{\rm path}/T$.\;
Set $\lambda_{t+1}=\max\{\lambda_{\rm join},\lambda_{\rm cross}\}$.\;
Set $\widehat\beta_A(\lambda_{t+1})=\mu-\lambda_{t+1}\theta$.\;
\eIf{$\lambda_{t+1}=\lambda_{\rm cross}$}{
Move $i_{\rm cross}$ from $A$ to $I$.\;
}{
Move $i_{\rm join}$ from $I$ to $A$.\;
}
$t\gets t+1$\;
}
\KwRet the path $\bigl(\lambda_t,\widehat\beta(\lambda_t)\bigr)$\;
\end{algorithm}
\end{minipage}\par
\section{Published Algorithm 3}\label{app:original-algorithm3}
Pseudocode adapted from Doriguello \textit{et al.}~\cite[Sec.~4.2]{Doriguello2025}.\par\nopagebreak
\noindent\begin{minipage}{\columnwidth}
\fontsize{8.5}{10.4}\selectfont
\DontPrintSemicolon
\SetKwInput{PathInput}{Input}
\SetKwInput{PathOutput}{Output}
\setcounter{algocf}{2}
\csname @twocolumnfalse\endcsname
\begin{algorithm}[H]
\caption{Approximate quantum LARS}
\PathInput{$X\in\mathbb R^{n\times d}$, $y\in\mathbb R^n$,
$T\in\mathbb N$, $\delta_{\rm path}\in(0,1)$, $\epsilon>0$, and bounds $\alpha_A\ge\|X_A^+X_{A^c}\|_1$ for $|A|\le T$.}
\PathOutput{An approximate path with objective error bounded by $\lambda\epsilon\|\widetilde\beta(\lambda)\|_1$ under the source assumptions.
Here $J_i$ is the sign-consistent joining value.}
$A\gets \operatorname*{arg\,max}_{j\in[d]}|X_j^{\mathsf T}y|$,
$I\gets[d]\setminus A$\;
$\lambda_0\gets\|X^{\mathsf T}y\|_\infty$,
$\widetilde\beta(\lambda_0)\gets0$, $t\gets0$\;
\While{$I\ne\varnothing$ and $t\le T$}{
Set $\eta_A=X_A^{\mathsf T}(y-X_A\widetilde\beta_A(\lambda_t))/\lambda_t$.\;
$\mu\gets X_A^+y$.\;
$\theta\gets (X_A^{\mathsf T}X_A)^+\eta_A$.\;
Compute $r=y-X_A\mu$ and $s=X_A\theta$ classically and load them into QRAM and KP-tree data structures.\;
$\Lambda_{i,\pm}\gets X_i^{\mathsf T}r/(\pm1-X_i^{\mathsf T}s)$ for $i\in I$\;
$C_i\gets(\mu_i/\theta_i)\mathbf 1[\mu_i/\theta_i\le\lambda_t]$ for $i\in A$\;
$i_{\rm cross}\gets\operatorname*{arg\,max}_{i\in A} C_i$,
$\lambda_{\rm cross}\gets C_{i_{\rm cross}}$\;
$c_\epsilon\gets1-\epsilon/(1+\alpha_A)$\;
Select $j\in I$ by approximate minimum finding
satisfying $J_j\ge c_\epsilon\max_{i\in I}J_i$ with probability $\ge1-\delta_{\rm path}/T$\;
$\lambda_{\rm join}\gets J_j/c_\epsilon$, $i_{\rm join}\gets j$\;
Set $\lambda_{t+1}=\min\{\lambda_t,\max\{\lambda_{\rm cross},
\lambda_{\rm join}\}\}$.\;
Set $\widetilde\beta_A(\lambda_{t+1})=\mu-\lambda_{t+1}\theta$.\;
\eIf{$\lambda_{t+1}=\lambda_{\rm cross}$}{
Move $i_{\rm cross}$ from $A$ to $I$.\;
}{
Move $i_{\rm join}$ from $I$ to $A$.\;
}
$t\gets t+1$\;
}
\KwRet the path $\bigl(\lambda_t,\widetilde\beta(\lambda_t)\bigr)$\;
\end{algorithm}
\end{minipage}\par
\section{Dequantised Algorithm 4}\label{app:algo4}
Pseudocode adapted from Doriguello \textit{et al.}~\cite[Sec.~4.3]{Doriguello2025}.\par
\nopagebreak
\noindent\begin{minipage}{\columnwidth}
\fontsize{8.5}{10.4}\selectfont
\DontPrintSemicolon
\SetKwInput{PathInput}{Input}
\SetKwInput{PathOutput}{Output}
\setcounter{algocf}{3}
\csname @twocolumnfalse\endcsname
\begin{algorithm}[H]
\caption{Dequantised LARS implementation}
\PathInput{$X,y,T,\delta_{\rm path},\epsilon$ and bounds $\alpha_A,\gamma_A$}
\PathOutput{Recorded knots and coefficients}
Initialise $A$, $\lambda_0$, and $\widetilde\beta(\lambda_0)$ as in Algorithm~3\;
\For{$t=0,\ldots,T-1$}{
Compute $\eta_A,\mu,\theta,r,s$ as in Algorithm~3\;
Compute the largest admissible crossing of a nonzero coefficient\;
Form $S$ from inactive features, excluding the most recent drop\;
Set $\lambda_{\rm join}\gets0$ with no selected join\;
\If{$|A|<n$}{
Stop if the supplied bounds fail the planner's range checks\;
Compute $q_r,q_s$ and estimate $a_i,b_i$ by importance sampling\;
\If{$S\ne\varnothing$}{
Select $j\gets\operatorname*{arg\,max}_{i\in S}\widehat J_i$\;
Set $\lambda_{\rm join}\gets\widehat J_j/(1-\epsilon/(1+\alpha_A))$\;
}
Compare with admissible exact roots of the dropped feature, retaining the larger candidate\;
}
Set $\lambda_{t+1}\gets\max\{0,\min\{\lambda_t,\max\{\lambda_{\rm cross},\lambda_{\rm join}\}\}\}$\;
Set $\widetilde\beta_A(\lambda_{t+1})\gets\mu-\lambda_{t+1}\theta$\;
Drop the crossing feature if its knot is selected. Otherwise add the selected joining feature if valid\;
Record the knot and coefficients. Stop at a terminal step or zero knot\;
}
\KwRet the recorded path\;
\end{algorithm}
\end{minipage}\par

\section{Constants of the Approximate Search Schedule}\label{app:search-constants}

The search used in Section~\ref{sec:window} has growth factor $a=8/7$, direct probes, and cap $2\lceil\sqrt N\rceil$. This appendix derives the fixed-target constant used in the main error budget, following generalised minimum finding~\cite{vanApeldoorn2020,ChenDeWolf2023}.

Let $p$ be the improving probability, $\sin^2\theta=p$, and $H=1/\sin(2\theta)$. At growth parameter $m$, a failed direct probe is followed by a uniformly random Grover count from $\{0,\ldots,\lceil m\rceil-1\}$. The complete attempt uses at most $2\lceil m\rceil\le4m$ preparation-or-inverse applications. For $p\le1/4$ and $m\ge H$, the averaged Grover success probability is~\cite{Boyer1998}
\[
 \frac12-\frac{\sin(4\lceil m\rceil\theta)}
 {4\lceil m\rceil\sin(2\theta)}\ge\frac14.
\]
Before reaching an acceptable prefix of mass $p_0\ge1/N$, every improving probability is at least $p_0$, so the cap exceeds $H$. If $m_0$ is the first growth value at least $H$, then $m_0<aH$. Before that threshold, the growth values form a geometric sequence whose last value $m_{\rm pre}$ is below $H$. Their total cost is less than
\[
 4\frac{a\,m_{\rm pre}}{a-1}<32H.
\]
Afterwards the expected cost is at most
\[
 4m_0\sum_{j\ge0}(3a/4)^j\le32H.
\]
Capping only decreases this cost. Since $H\le1/\sqrt{3p}$ for $p\le1/4$, the sum is below $40/\sqrt p$. For $p>1/4$, a direct probe fails with probability at most $3/4$, and the expected attempt cost is at most $4\sum_{j\ge0}(3a/4)^j=28<40/\sqrt p$. Conditional on improvement, both direct and amplified samples have the original distribution conditioned on that improvement.

\emph{Ideal search.} Consider first an estimator with only good outcomes.
Uniform preparation of the $N$ addresses gives each real address mass $1/N$.
If $F_x=\Pr(X\le x)$ and $q_x=\Pr(X=x)$, the probability of visiting key $x$
is $q_x/F_x$, and the preceding argument gives the fixed-target
bound $40/\sqrt p$ for improving probability $p$. Hence the expected number of
applications is at most
\begin{equation}
\begin{aligned}
 2+40\sum_{x>\mathrm{target}}
 \frac{\Pr(X=x)}{\Pr(X\le x)\sqrt{\Pr(X<x)}}
 &\le 2+\frac{80}{\sqrt{p_0}}\\
 &\le82\sqrt N,
\end{aligned}
\end{equation}
where the first term accounts for direct samples of real addresses, whose
total probability is at least $1/2$, and the sum is bounded by telescoping,
\[
 \frac{F_x-F_{x^-}}{F_x\sqrt{F_{x^-}}}
 \le2\left(\frac1{\sqrt{F_{x^-}}}-\frac1{\sqrt{F_x}}\right),
\]
with ties grouped into one key value. By Markov's inequality, an allowance of
$\lceil164\sqrt N\rceil$ applications fails with probability at most $1/2$,
so $R$ independent restarts fail with probability at most
$2^{-R}\le\delta/2$. Including the final-attempt overshoot, the total number of
calls is at most $K$.

\section{Proof of the Row-Lookup Lower Bound}\label{app:row-lookup-proof}

\begin{proof}
\emph{Hard LARS states.} Write $n=2n'$ and pair identical inactive rows. Let the active column $X_A$ alternate $+1,-1$ in each pair. Choose $y=\mathbf 1_n+2hX_A$, where $h=2^{w-f-2}$. Then the active least-squares coefficient is $X_A^+y=2h$, the residual intercept is $r=\mathbf 1_n$, and $s=X_A/n$. For each inactive feature, encode entries as $h z_{k'j}+e_{kj}$, where $z\in\{0,1\}^{n'\times d}$ and the low-order terms are identical within each row pair. The encoded integer for $h$ is $2^{w-2}$. Set $e_{kj}=2^{-f}(2^{w'}+E_{kj})$, where $E_{kj}\in\{0,\ldots,2^{w'}-1\}$ and $w'=w-\lceil\log_2n\rceil-4$. There are $w'$ freely varying low-order bits per entry; the fixed positive offset ensures every candidate value is positive. These values fit the signed $w$-bit representation and satisfy $0<e_{kj}<h/(2n)$. Paired-row cancellation gives $b_j=0$, including after symmetric rounding of $s$, and
\[
 a_j=2hW_j+\epsilon_j,\qquad
 W_j=\sum_{k'}z_{k'j},\qquad 0<\epsilon_j<h/2.
\]
The active correlation with $y$ is $2nh$, while every inactive correlation is $a_j<nh+h/2<2nh$. Thus $\lambda_0=2nh$ is a valid initial knot with the active feature entering alone. Every inactive joining value is positive and below this knot. Since $r$ and the matrix entries are represented exactly, the encoded joining-value order agrees with Hamming-weight order whenever the weights differ. The response, active column, residual intercept, direction, and initial knot are independent of $z$ and $E$.

\emph{Lookup query lower bound.} Fix any low-order completion $E$. For $n'\ge2$, put $t=\lfloor n'/2\rfloor$, fix the last candidate's decision column to have weight $t$, and restrict every other decision column to weight $t-1$ or $t+1$. The last candidate is the unique maximiser if all other columns have weight $t-1$; otherwise every maximiser has weight $t+1$. Consequently the returned index alone decides the OR of $d-1$ promised weight tests, with no verification queries.

For one such test, relate a weight-$(t-1)$ string to all weight-$(t+1)$ strings obtained by flipping two zero bits. The two relation degrees are $\binom{n'-t+1}{2}$ and $\binom{t+1}{2}$, and the corresponding per-bit degrees are $n'-t$ and $t$. The nonnegative adversary bound is therefore at least
\[
 \sqrt{\frac{\binom{n'-t+1}{2}\binom{t+1}{2}}
 {(n'-t)t}}
 =\frac12\sqrt{(n'-t+1)(t+1)}=\Omega(n').
\]
Composition with OR gives $\Omega(n'\sqrt{d-1})=\Omega(n\sqrt d)$ bit queries~\cite{Ambainis2002,Hoyer2007,Lee2011}. For $n'=1$, the restriction to a unique marked decision bit is ordinary unstructured search and gives $\Omega(\sqrt d)$. One row lookup is simulated by one decision-bit query and a known XOR of the fixed low-order word, so the same lower bound holds for row lookups for every fixed $E$. Truncating a random query count at twelve times its worst-case expectation reduces success by at most $1/12$ by Markov's inequality, leaving success at least $7/12>1/2$ and preserving the bounded-error lower bound.

\emph{Circuit counting.} A Clifford+$T$ circuit on $q$ qubits with at most $\Gamma$ $T$ gates can realise at most $2^{2q\Gamma+O(q^2)}$ distinct unitaries~\cite{Low2024}. For one row and fixed decision bits, its $2^{dw'}$ low-order completions give distinct lookup actions even when auxiliary inputs are restricted to zero. Thus the fraction admitting a lookup with at most $\Gamma$ $T$ gates is at most $2^{2q\Gamma+O(q^2)-dw'}$. Taking a union over all $2^d$ decision-bit patterns in that row gives $2^{d+2q\Gamma+O(q^2)-dw'}$; choosing $\Gamma$ at the stated threshold makes this fraction at most $2^{-d}$. For a fixed bounded-fan-in gate set of size $g_0$ and maximum fan-in $r_0$, at most $(1+g_0q^{r_0})^{G+1}$ circuits on $q$ labelled wires have at most $G$ gates. Choosing $(G+1)\log_2(1+g_0q^{r_0})<d(w'-2)$ makes the fraction with fewer gates, after the union over decision-bit patterns, less than $2^{-d}$, giving the stated $\widetilde\Omega(d(w'-2))$ bound.

A union bound over the $n'$ distinct row tables and both gate counts leaves one completion $E_*$ for which every row lookup satisfies both bounds for \emph{every} decision table $z$, since $2n'2^{-d}=n2^{-d}<1$. Duplicate rows use the same table. The query lower bound holds on the family with this $E_*$ fixed and $z$ varying; hence there is a $z_*$ on that same family requiring $\Omega(n\sqrt d)$ expected calls. Each call executes a complete stateless lookup with the per-call lower bound, including on adaptive or random branches. Multiplication therefore bounds the expected total cost on the single instance $(E_*,z_*)$. The model charges full blocks and excludes cross-call fusion, amortised lookup state, and table-dependent advice. Finally, $w'\ge3$ gives $dw'-2d\ge dw'/3$; if $q^2\le c\,dw'$ with $c$ sufficiently small, the remaining numerator is $\Omega(dw')$. Using $q=O(\sqrt{dw'})$ yields the stated $\Omega(nd\sqrt{w'})$ $T$-gate consequence.
\end{proof}

\section{Test fixtures}\label{app:fixtures}

The structured exact-phase fixtures use the standard basis vectors $e_j$
of $\mathbb R^2$ and zero columns.
\[
\begin{aligned}
X_+&=[e_1,e_2,0], & X_-&=[e_1,-e_2,0,0],\\
y_+&=y_-=(2,7/4)^{\mathsf T}.
\end{aligned}
\]
The multi-join fixture is
\[
X_m=\begin{bmatrix}1&0&0&0\\0&1&1&0\\0&1&-1&0\end{bmatrix},
\qquad y_m=(3,2,0)^{\mathsf T}.
\]
All three use $\alpha=0$, $\gamma=1$, $\epsilon=0.5$,
$\delta_{\rm path}=0.1$, two-bit phase estimation, and selector seeds
$1,\ldots,5$. The event horizons are two for $X_\pm$ and three for $X_m$.
The supported eigenphases lie in $\{0,\pm1/4,1/2\}$, so the planner can
certify exact phase estimation directly from the fixture data.

The stochastic-window path uses
\[
X_w=\begin{bmatrix}1&0&0\\0&1&1/4\end{bmatrix},
\qquad y_w=(2,63/64)^{\mathsf T}.
\]

The compositional fixtures A, B, and C use $s=0$, $\alpha=0$, $\gamma=0.5$, and $r=(0.62,0.38)^{\mathsf T}$, with
\[
\begin{aligned}
X^{(A)}&=\begin{bmatrix}0.93&0.71&0.81&0.37\\0.55&0.83&0.627&0.97\end{bmatrix},\\
X^{(B)}&=\begin{bmatrix}0.93&0.88&0.90&0.37\\0.55&0.628&0.587&0.97\end{bmatrix},\\
X^{(C)}&=\begin{bmatrix}0.93&0.71&0.60&0.20\\0.55&0.83&0.547&0.463\end{bmatrix}.
\end{aligned}
\]

\section*{Code and Data Availability}
Source code, validation scripts, and numerical records will be made public at \url{https://github.com/nausherwan-malik/qLASSO}.

\section*{Acknowledgments}
The authors thank Dr Zubair Khalid, Department of Electrical Engineering,
Lahore University of Management Sciences, for reviewing this work and for his
insightful comments and suggestions.

\section*{Use of AI Tools}
The authors designed the method and architecture, developed the experimental protocols, and conducted the
analysis. AI agents (Claude and Codex) assisted with code development and
manuscript editing.

\balance
\bibliographystyle{IEEEtran}
\bibliography{references}

\end{document}